\documentclass[a4paper,UKenglish,cleveref, autoref, thm-restate, authorcolumns]{lipics-v2021}

\hideLIPIcs  

\title{Point Set Mappings under Grouped Translation} 

\author{Thomas C. van Dijk}{TU Eindhoven, the Netherlands}{t.c.v.dijk@tue.nl}{https://orcid.org/0000-0001-6553-7317}{}

\author{Erwin Glazenburg}{Utrecht University, the Netherlands}{e.p.glazenburg@uu.nl}{https://orcid.org/0009-0003-6645-4240}{}

\author{Lotte Lakeman}{TU Eindhoven, the Netherlands}{Lottelakeman2001@gmail.com}{}{}

\author{Wouter Meulemans}{TU Eindhoven, the Netherlands }{w.meulemans@tue.nl}{https://orcid.org/0000-0002-4978-3400}{Partially supported by the Dutch Research Council (NWO) under project number VI.Vidi.223.137.}

\author{Anna Schenfisch}{KTH, Sweden}{schenf@kth.se}{https://orcid.org/0000-0003-2546-5333}{Supported by the Göran Gustafsson Foundation, the Swedish e-Science Research Centre (SeRC), and the Wallenberg AI, Autonomous Systems and Software Program (WASP).}

\author{Arjen Simons}{TU Eindhoven, the Netherlands }{a.simons1@tue.nl}{https://orcid.org/0009-0008-1271-180X}{Supported by the Dutch Research Council (NWO) under project number VI.Vidi.223.137.}

\author{Kevin Verbeek}{TU, Eindhoven, the Netherlands}{k.a.b.verbeek@tue.nl}{https://orcid.org/0000-0003-3052-4844}{}

\authorrunning{T. C. van Dijk, et al.}

\Copyright{Thomas van Dijk, Erwin Glazenburg, Lotte Lakeman, Wouter Meulemans, Anna Schenfisch, Arjen Simons and Arjen Simons} 



\category{} 

\relatedversion{} 

\acknowledgements{Research on the topic of this paper was initiated at the 9th Workshop on Applied Geometric Algorithms (AGA 2025) in Otterlo, The Netherlands, supported by the Dutch Research Council (NWO) under project no. VI.Veni.212.260.}

\nolinenumbers 

\EventEditors{John Q. Open and Joan R. Access}
\EventNoEds{2}
\EventLongTitle{42nd Conference on Very Important Topics (CVIT 2016)}
\EventShortTitle{CVIT 2016}
\EventAcronym{CVIT}
\EventYear{2016}
\EventDate{December 24--27, 2016}
\EventLocation{Little Whinging, United Kingdom}
\EventLogo{}
\SeriesVolume{42}
\ArticleNo{23}

\usepackage{xspace}

\newcommand{\Reals}{\mathbb{R}}
\newcommand{\Fam}{\mathcal{F}}
\newcommand{\SuperFam}{\overline{\Fam}}

\newcommand{\mypar}[1]{\smallskip\noindent\textbf{#1}}

\usepackage{multirow}
\usepackage{amsmath}
\usepackage{amssymb}
\usepackage{pifont}

\usepackage{thm-restate}
\usepackage{tablefootnote}
\usepackage{tabu}
\usepackage{booktabs}
\usepackage{threeparttable}

\usepackage{xcolor}
\usepackage{xcolor,colortbl}

\begin{document}

\maketitle

\begin{abstract}
Given two point sets of equal size, it is natural to ask how similar these sets are, and how transformations from one to the other lead to similarity measures. 
In such transformations, being able to treat groups of points similarly may indicate a higher degree of similarity. Such grouped transformations find applications, for example, in estimating visual complexity of animated transitions or in point set registration.
Here, we focus on translations as the permitted operations. 

We improve various results in the framework for matched point sets introduced by Meulemans, Simons, and Verbeek, and explore new variants.
First, we introduce greatly improved algorithms for minimizing the total translation length when groups can be chosen freely, by linking the problem to minimum zonotopes. 
We then develop optimal and approximation algorithms for the previously unexplored setting of selecting a minimal number of groups from a pre-specified family. 
Furthermore, we extend the framework by also considering the unmatched setting, where the choice of which point translates to which other point is to be optimized. 
Finally, we characterize which distance measures in the extended framework are metrics and show that some strongly violate the triangle~inequality. 
\end{abstract}

\section{Introduction}
\label{sec:intro}
Similarity between geometric objects is a common theme in computational geometry, with various measures having been proposed and studied to capture different notions of similarity for different objects.
Transformations between geometric objects can often be inferred from or lead to similarity measures. 
While transformations can be described by moving each geometric primitive independently, they often exhibit additional structure, as multiple primitives might undergo the same, or similar, transformations. Exploiting these shared transformations can provide a more concise description, and thus also indicate higher similarity.

These grouped transformations arise in different contexts. In data visualization, objects that move in unison can be perceived as a single group, making common motion relevant for understanding or quantifying the \emph{visual complexity} of animated transitions \cite{PointSetMappings}. Similarly, when transforming configurations of moving objects, applying a common operation to multiple objects may be preferable to controlling them individually.
Point-set registration \cite{coherentPointDrift} looks for a single transformation of the entire object such that the points are best aligned -- in settings where point sets reflect reconfigurable objects, using multiple transformations on different groups becomes a natural question.
In phylogeny, a change along a branch of an evolutionary tree affects all descendant species, and finding a parsimonious explanation of observed characteristics amounts to minimizing the number of changes \cite{fitch1971toward}. 

These examples motivate the study of grouped point-set transformations; here we focus on translations as the permitted operations. Specifically, given two point sets in Euclidean space, the goal is to transform one into the other by translating subsets of points, called \emph{groups}. Groups may overlap, and each point's displacement is the sum of translations applied to its groups. Recently, Meulemans, Simons and Verbeek~\cite{PointSetMappings} introduced a framework for studying such transformations. Their framework distinguishes variants along two dimensions: the allowed groups (prescribed, required to be disjoint or hierarchical, or chosen freely) and the optimization criterion (minimal number of groups, or minimal total length). This framework assumes a fixed matching between the two point sets. However, in other applications such as point-set registration, no prior matching is available: finding an appropriate matching is then part of the problem. This affects which groups can move together and, consequently, the transformation cost and similarity between the point sets.

\subparagraph{Contributions.}
We improve several results from the framework of \cite{PointSetMappings} and extend it to \emph{unmatched} point sets. See \cref{tab:overview_matched,tab:overview_unmatched} for an overview of our and previously known~results.

We study minimizing the total translation length without constraints on the groups (\autoref{sec:zonotopes}). 
In $\Reals^2$, we greatly improve the results for the matched variant by providing a polynomial-time algorithm, and give a $\pi$-approximation for the unmatched variant. For any fixed dimension $d \geq 2$, we provide $(1+\varepsilon)$-approximation algorithms for both variants.
In \autoref{sec:given}, we consider the previously unexplored setting of minimizing the number of groups selected from a prescribed family of groups. Though this problem is NP-hard in general (\autoref{sec:complexity}), we describe an exact algorithm if the prescribed family is hierarchical,  and an approximation algorithm if the prescribed family is close to hierarchical. 

Our results on computational complexity, Logarithmic inapproximability, and further approximation algorithms are gathered in \autoref{sec:complexity}.
Finally, in \autoref{sec:metrics} we establish which distance measures induced by the framework are metrics on equal-sized point sets.

\subparagraph{Related work.}
The framework of \cite{PointSetMappings} studies most combinations of objectives and group constraints, but does not consider the setting of minimizing the number of groups selected from a prescribed family of groups.
When the prescribed groups form a hierarchy, this problem is closely related to the \emph{small parsimony} problem on a fixed tree \cite{fitch1971toward}, a classic problem in phylogenetics. Small parsimony has also been studied on phylogenetic networks using treewidth-based algorithms \cite{scornavacca2022treewidth}. These formulations do not, however, capture the general case of prescribed groups, since overlapping groups contribute additively, whereas nodes with multiple parents in phylogenetic networks do not combine their parent states~additively. 

When groups can be chosen freely, and the total group translation length is minimized, an exact algorithm in one dimension and a $1.307$-approximation algorithm in two dimensions are known~\cite[Thm. 10]{PointSetMappings}, leaving the exact complexity in higher dimensions unresolved. This problem has a natural connection to geometric optimization problems over zonotopes \cite{guibas2003zonotopes}. We discuss this connection in detail in \autoref{sec:zonotopes}.

The unmatched setting is related to classical point-set matching and registration.  Many classical registration methods seek a single global transformation aligning two point sets \cite{coherentPointDrift}, whereas our setting allows for multiple additive translations tied to (constrained) groups, enabling motion that cannot be expressed in these classic registration models.

A simple special case where the prescribed groups comprise one group containing all points, and a singleton group for each point, is closely related to classical point-set matching under translation. For squared Euclidean distance, the optimal global translation aligns the centroids \cite{horn1987closed}, while other metrics such as Euclidean distance are more complicated. Point set matching has also been studied under a variety of distance measures, allowed transformations and assumptions on whether the point sets have equal cardinality \cite{alt2000discrete}. 
Geometric partial matching also considers differently-sized sets \cite{agarwal2019partialMatching}, but optimizes pairwise matching costs rather than shared group translations.
Matching costs are typically based on the $L_1$ (Manhattan), $L_2$ (Euclidean), or $L_2^2$ distance and take the sum of distances of matched points or some bottleneck measure. Such objectives score matched pairs independently, whereas group-based translation couples the motion of points within a group. Other well-known metrics, such as the Earth Mover's Distance \cite{cohen1999earth}, address weighted point sets, which we do not consider.

\begin{table}[h]
\caption{Matched problem classification overview.}
\label{tab:overview_matched}
\small
\begin{tabu} to \linewidth {X[1.3,l,m]|X[0.6,l,m]|X[3,l,m]X[0.8,c,m]|X[2,l,m]X[0.7,c,m]}
        \toprule
        \bfseries Constraint & 
        \bfseries d &
        \bfseries Cardinality & \bfseries Metric &
        \bfseries Length & \bfseries Metric  \\  
        \midrule
        
        \multirow{3}{*}[-0.5ex]{Given} & \multirow{3}{*}[-0.5ex]{$d \geq 1$}  &  NP-hard (Th.~\ref{thm:givenishard}) & \multirow{3}{*}[-0.5ex]{$\checkmark$} & \multirow{3}{*}[-0.5ex]{Polynomial \cite{PointSetMappings}}  & \multirow{3}{*}[-0.5ex]{$\checkmark$} \\
        &  & $O(n\log n)$ if laminar (Th.\ref{thm:matchedgiventreecount}) &  & &  \\ 
        &  & Additive approx. (Th.~\ref{thm:matchedgivenneartreecount}) & & &  \\
        \midrule
        
        Disjoint & $d \geq 1$ &  $O(n \log n)$ \cite{PointSetMappings}  & $\times$ & $O(n \log n)$ \cite{PointSetMappings} & $\times$ \\ 
        \midrule
        
        \multirow{2}{*}[-0.5ex]{Hierarchical} & $d = 1$ &  \multirow{2}{*}[-0.5ex]{$O(n \log n)$ \cite{PointSetMappings}} & \multirow{2}{*}[-0.5ex]{$\times$} & $O(n \log n)$ \cite{PointSetMappings} & $\checkmark$ \\ 
         & $d \geq 2$ &  &  & NP-hard \cite{PointSetMappings} &  $\times$   \\ 
        \midrule
        
        \multirow{3}{*}[-0.5ex]{Free} &$d = 1$ & \multirow{3}{*}[-0.5ex]{NP-hard\footnotemark{} \cite{PointSetMappings}}  & \multirow{3}{*}[-0.5ex]{$\checkmark$} & $O(n \log n)$ \cite{PointSetMappings} & \checkmark \\ 
         & $d=2$ &  &  & $O(n\log^2 n)$  (Th.~\ref{thm:MLFT_poly_algo}) & $\checkmark$ \\
         & $d \geq 3$ &   &  & FPTAS (Th.~\ref{thm:MLFT_higher_d_solution}) & $\checkmark$  \\
        \bottomrule
        \end{tabu}
\end{table}

\footnotetext{\internallinenumbers This result is for monotone MCFT (see \autoref{sec:complexity}).}


\begin{table}[h]
\caption{Unmatched problem classification overview.}
\label{tab:overview_unmatched}
\small
\begin{tabu} to \linewidth {X[1.3,l,m]|X[0.6,l,m]|X[3,l,m]X[0.8,c,m]|X[2,l,m]X[0.7,c,m]}
        \toprule
        \bfseries Constraint & 
        \bfseries d &
        \bfseries Cardinality & \bfseries Metric &
        \bfseries Length & \bfseries Metric  \\  
        \midrule
        
        Given & $d \geq 1$  & NP-hard (Th.~\ref{thm:givenishard}) & $\times$ & NP-hard (Th.~\ref{thm:givenishard}) & $\times$ \\
        \midrule
        
        Disjoint & $d \geq 1$ &  Inapproximable\footnotemark{} (Th.~\ref{thm:unmatched_MCDT_approx_hardness}, \ref{thm:unmatched_MCDT_W2hard})  & $\times$ & NP-hard (Th.~\ref{thm:unmatched_MLDT-NPhard}) & $\times$ \\ 
        \midrule
        
        \multirow{2}{*}[-0.5ex]{Hierarchical} & $d = 1$ &  \multirow{2}{*}[-0.5ex]{Inapproximable\addtocounter{footnote}{-1}\footnotemark{}(Th.~\ref{thm:unmatched_MCDT_approx_hardness}, \ref{thm:unmatched_MCDT_W2hard})} & \multirow{2}{*}[-0.5ex]{$\times$} & $O(n\log n)$ (Th.~\ref{thm:unmatched_1D_MLHT}) & $\checkmark$ \\ 
         & $d \geq 2$ &  &  & NP-hard (Th.~\ref{thm:unmatched_MLHT-NPhard}) &  $\times$   \\ 
        \midrule
        
        \multirow{3}{*}[-0.5ex]{Free} &$d = 1$ & \multirow{3}{*}[-0.5ex]{NP-hard\addtocounter{footnote}{-2}\footnotemark{} (Th.~\ref{thm:unmatched_MCFT_NPhard})}  & \multirow{3}{*}[-0.5ex]{$\checkmark$} & $O(n \log n)$ (Th.~\ref{thm:unmatched_1D_MLHT}) & \checkmark \\ \arrayrulecolor{lightgray} \cline{2-2} \cline{5-6} \arrayrulecolor{black}
         & \multirow{2}{*}[-0.7ex]{$d \geq 2$} &  &  & $c$-approx. (Th.~\ref{thm:unmatched_MLFT_zonoid_approx}) & \multirow{2}{*}[-0.7ex]{$\checkmark$} \\
         &   &   &  & PTAS (Th.~\ref{thm:unmatched_MLFT_PTAS}) &   \\
        \bottomrule
        \end{tabu}
\end{table}

\stepcounter{footnote}\footnotetext{\internallinenumbers NP-hard to approximate within a factor of $c\log n$ and $W[2]$-hard to approximate within any constant factor, parameterized by the number of groups.}

\section{Preliminaries}
\label{sec:prelim}
In this section, we formalize the problem classification and notation introduced by Meulemans, Simons and Verbeek~\cite{PointSetMappings} and introduce the unmatched setting.

\subparagraph{Matched.} In the matched setting \cite{PointSetMappings}, the input consists of two point sets $A = \{a_1, \ldots, a_n\}$ and $B = \{b_1, \ldots, b_n\}$ of equal size $n$ in $\Reals^d$, with a matching $\phi: A \rightarrow B$, such that $\phi(a_i) = b_i$. 
A solution to this problem consists of a pair $(\Fam, \tau)$, where $\Fam \subseteq \mathcal{P}([n])$ is a family of subsets of $[n] = \{1, \ldots, n\}$ indicating the points in $A$ by index, and $\tau : \Fam \rightarrow \Reals^d$ describes the translation vectors for the subsets defined by $\Fam$.
We refer to a subset $G \in \Fam$ as a  \emph{group}, 
and the corresponding translation as a \emph{group translation}. Note that a single point may be part of multiple groups.
Since only relative positions of matched points are relevant, we can represent the input equivalently by the difference vectors $\Delta = \{\delta_1, \ldots,\delta_n\}$ with $\delta_i = b_i - a_i$.

Let $\Fam_i \subseteq \Fam$ be only those groups that contain index $i$. A solution $(\Fam, \tau)$ is \emph{valid} if $\sum_{G\in\Fam_i}\tau(G) = \delta_i$ for all $i \in [n]$, i.e., if the total movement of all groups places each point of~$A$ to its matched point in $B$. The different problem variants in the framework arise from constraints on the family $\Fam$, and two separate optimization criteria.

\subparagraph{Family constraints.}
\begin{description}
    \item[(G)iven:] A superfamily $\SuperFam$ of $N$ groups is part of the input; we are to choose a family $\Fam \subseteq \SuperFam$. 
    \item[(D)isjoint:] All groups in $\Fam$ must be disjoint.
    \item[(H)ierarchical:] The sets in $\Fam$  must form a hierarchy, meaning that it is a laminar set family.
    \item[(F)ree:] There is no restriction on $\Fam$.
\end{description}

\subparagraph{Optimization criteria.}
\begin{description}
    \item[(C)ardinality:] The number of groups in $\Fam$, or $|\Fam|$.
    \item[(L)ength:] The total length translated by all groups, computed as $\sum_{G\in\Fam}\|\tau(G)\|$, where $\|\cdot\|$ indicates the Euclidean norm in $\Reals^d$.
\end{description}

\subparagraph{Unmatched.} We generalize \cite{PointSetMappings} by considering the case that the matching $\phi: A \rightarrow B$ is not given, but must be determined as part of the solution. Let~$\Phi$ be the set of all matchings between~$A$ and~$B$. Given two point sets $A, B \subset \Reals^d$ of equal size~$n$, we seek a matching $\phi \in \Phi$ together with a feasible solution $(\Fam, \tau)$ to the corresponding matched problem that minimizes Cardinality or Length. Each matching $\phi$ readily defines a collection $\Delta$ of difference vectors $\delta_i = \phi(a_i) - a_i$, which forms an instance of the matched problem. 

\subparagraph{Naming scheme.}
Following \cite{PointSetMappings}, we name problem variants using acronyms of the form \emph{Minimum} [Complexity measure] [Family constraint] \emph{Transformation}, taking the first letter of the respective options. We prefix these acronyms with \emph{matched} or \emph{unmatched} to distinguish the two settings. For example, matched MLHT denotes the Minimum Length Hierarchical Transformation problem, i.e., given $\Delta$, find a solution $(\Fam, \tau)$ in which $\Fam$ is hierarchical and $\sum_{G\in \Fam}\|\tau(G)\|$ is minimized over all hierarchical solutions.

We also refer to an optimal solution of a matched variant as, e.g., an \emph{MLHT} of $\Delta$. Any additional restrictions on the optimization problems are stated in the respective results.

\section{Zonotope-based methods (MLFT)}
\label{sec:zonotopes}
In this section, we present algorithms for the Minimum Length Free Transformation (MLFT) problem. We first consider the matched setting, where previous work established a $1.307$-approximation in $\Reals^2$. We improve upon this by characterizing solutions to the MLFT problem as enclosing zonotopes, leading to an exact polynomial-time algorithm in $\Reals^2$ and a $(1+\varepsilon)$-approximation in dimensions $d > 2$. Next, we use the characterization as enclosing zonotopes to obtain a constant-factor approximation and a PTAS in the unmatched setting.  

\subsection{Matched Free Length}\label{sec:matchedFL}
Consider a solution $(\Fam, \tau)$ to an instance of the MLFT problem with difference vectors $\Delta$. Let $u$ be any unit vector in $\Reals^d$, and let $\Fam_u \subseteq \Fam$ be the subset of groups $G$ for which $\tau(G)$ lies in the direction of $u$. For any unit vector $u$ for which $\Fam_u \neq \emptyset$ we define a generator vector $g_u = (\sum_{G \in \Fam_u} \|\tau(G)\|) \,u$. Let $\{g_1, \ldots, g_m\}$ be the full set of generators of a solution $(\Fam, \tau)$. 

\begin{figure}[h]
    \centering
    \includegraphics[]{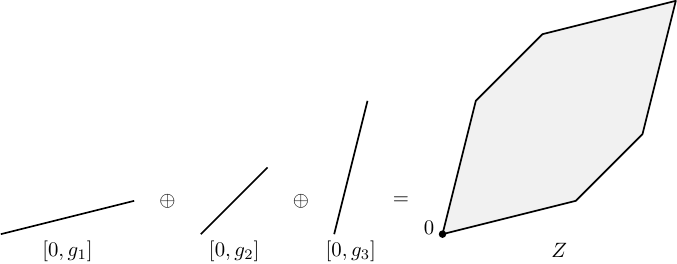}
    \caption{Zonotope $Z$ is the Minkowski sum ($\oplus$) of the line segments $[0,g_1], [0,g_2]$, and $ [0,g_3]$.}
    \label{fig:zonotope_example}
\end{figure}

Now consider any difference vector $\delta \notin \Delta$ that can be written as 
$\delta = \sum^m_{j=1} \lambda_j g_j$ with $\lambda_j \in [0,1]$ for all $j$. 
By partially ``traveling along'' with some of the groups in $\Fam$, we can add~$\delta$ to $\Delta$ without increasing the total cost of the solution. 
This implies that the generators alone are sufficient to characterize the cost of a solution, which we make more precise in the lemma below. The corresponding region $Z = \{\sum^m_{j=1}\lambda_j v_j \mid \lambda_j \in[0, 1] \}$ is convex and is equivalent to the Minkowski sum of all line segments $\bigoplus_{j=1}^m[0, g_j]$, where $[0, g_j]$ denotes the line segment between the origin and the vector $g_j$. Thus, $Z$ is a \emph{zonotope} and its \emph{length} is defined as the sum of the lengths of its generating line segments (see \autoref{fig:zonotope_example}). In the following, let $\Delta^0=\Delta \cup \{0\}$, where $0$ refers to the origin.

\begin{restatable}{lemma}{MLFTzonotopeEquivalence}
\label{lem:MLFT_zonotope_equivalence}
The optimal MLFT cost equals the length of a min-length zonotope enclosing~$\Delta^0$.
\end{restatable}
\begin{proof}
By the construction described above, every MLFT solution $(\Fam, \tau)$ induces a zonotope~$Z$ containing $\Delta^0$. Observe that the length of $Z$, which is defined as the total length of its generators, is equal to the cost of $(\Fam, \tau)$. Hence, the length of a min-length enclosing zonotope is at most the cost of the optimal MLFT.

Conversely, let $Z$ be a zonotope containing $\Delta^0$, represented as the Minkowski sum $Z = \bigoplus^m_{j=1}[s_j, t_j]$, where $[s_j, t_j]$ is the line segment between $s_j, t_j \in \Reals^d$. We first show that we can assume that $s_j = 0$ for all $j$. Since $0 \in Z$, there exist points $p_j \in [s_j, t_j]$ such that $\sum_{j=1}^m p_j = 0$. Thus, translating each segment $[s_j, t_j]$ by $-p_j$ does not change the Minkowski sum. Since each segment $[s_j - p_j, t_j - p_j]$ contains the origin, we rewrite it as $[0, s_j - p_j] \oplus [0, t_j - p_j]$. This may increase the number of generators, but preserves their total length. Thus, we may assume that $Z$ is generated by line segments of the form $[0, g_j]$. Every difference vector $\delta_i \in \Delta$ can now be expressed as $\delta_i = \sum^m_{j = 1}\lambda_{ij} g_j$ with $\lambda_{ij} \in [0, 1]$.

To construct a corresponding MLFT solution $(\Fam, \tau)$, consider each generator $g_j$ separately. Sort its distinct coefficients $\lambda_{ij}$ as $0 = \alpha_0 < \alpha_1 < \ldots <\alpha_r \leq 1$. For each $k \in [r]$, create a group $G_k = \{i \mid \lambda_{ij} \geq \alpha_k\}$ with translation vector $\tau(G_k) = (\alpha_k - \alpha_{k-1})\,g_j$. Each point $a_i$ thus receives exactly the translation $\lambda_{ij} g_j$ from the groups associated with $g_j$. If we sum these contributions over all generators, then we realize every difference vector $\delta_i$. Observe that the total length of group translations associated with $g_j$ is at most $\|g_j\|$. Thus, the cost of the constructed solution $(\Fam, \tau)$ is at most the length of $Z$, which concludes the proof.
\end{proof}

In two dimensions, the length of a zonotope $Z$ (also called \emph{zonogon} in $\Reals^2$) equals half its perimeter $\text{per}(Z)$, since each generator contributes twice to its perimeter~\cite{guibas2003zonotopes}. Thus, by \autoref{lem:MLFT_zonotope_equivalence}, the optimal MLFT cost in $\Reals^2$ is half the perimeter of the min-perimeter zonogon $Z$ enclosing $\Delta^0$. To efficiently compute this zonogon, we exploit the property that, in $\Reals^2$, a convex polygon is a zonogon if and only if it is centrally symmetric~\cite{guibas2003zonotopes}.

For any center $c\in \Reals^2$, let $2c-\Delta^0 = \{2c-\delta \mid \delta\in \Delta^0\}$ denote the reflection of $\Delta^0$ through $c$, and define $Z(c) = \text{CH}(\Delta^0 \cup (2c-\Delta^0))$, where CH denotes the convex hull. By construction, $Z(c)$ is a centrally symmetric convex polygon containing $\Delta^0$, and hence a zonogon. To compute the min-perimeter zonogon, we can minimize $\text{per}(Z(c))$ over all $c \in \Reals^2$ using an algorithm by Ahn and Cheong~\cite{ahn2012aligning}.

\begin{restatable}{lemma}{MLFTminperzonotope}
\label{thm:MLFT_min_per_zonotope}
    Given a set $P$ of $n$ points in $\Reals^2$, a min-perimeter zonogon enclosing $P$ can be computed in $O(n\log^2 n)$ time.    
\end{restatable}

We can use \autoref{thm:MLFT_min_per_zonotope} to construct an optimal zonogon $Z$ for an MLFT instance $\Delta$, but we must still construct a valid corresponding solution $(\Fam, \tau)$. As the proof of Lemma~\ref{lem:MLFT_zonotope_equivalence} is constructive, we can use it directly to build $(\Fam, \tau)$, but this may lead to $n$ groups for each generator. In the worst case, there are $m = O(n)$ generators, which would lead to $O(n^2)$ groups. Instead, we use the geometry of zonogons to reduce the number of groups to $O(n)$. 

In the following, let $Z$ be a zonogon, and assume without loss of generality that the leftmost point $v_0$ is at the origin and that its generator vectors $\{g_1, \ldots, g_m\}$ all have strictly positive $x$-coordinates (this can be achieved via rotation and translation). The generators are ordered counterclockwise by angle, such that the consecutive vertices $v_j = \sum_{k=1}^j g_k$ for $0 \leq j \leq m$, form the lower boundary chain $L$.

\begin{figure}[h]
        \centering
        \includegraphics[page=2]{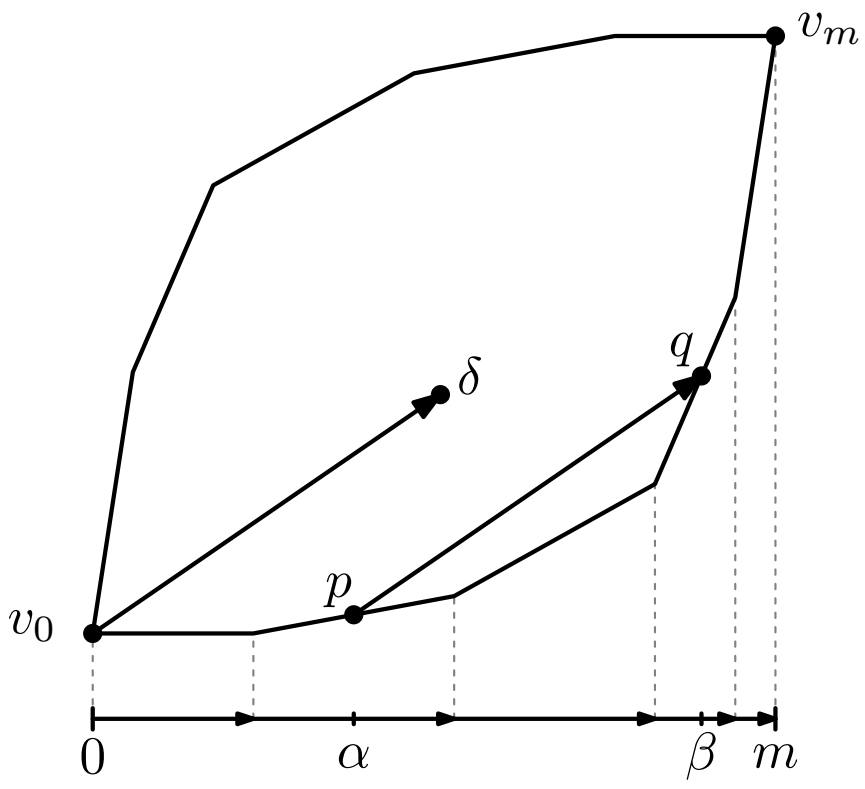}
        \caption{
        Point $\delta \in Z$ represented by the interval $[\alpha, \beta] \subseteq [0, m]$ for points $p, q \in L$ with $\delta = q-p$.
        }
        \label{fig:two-fractional-generator-representation}
\end{figure}

\begin{restatable}{lemma}{MLFTtwodpointrepresentation}
    \label{lem:MLFT_2d_point_representation}
    For every point $\delta \in Z$ we can define a \emph{representing interval} $[\alpha, \beta] \subseteq [0, m]$ such that $\delta = \sum^m_{k=1}\lambda_k g_k$, where $\lambda_k = \big|[\alpha, \beta] \cap [k-1,k]\big|$. This interval can be computed in $O(\log m)$ time, where $m$ is the number of generators of $Z$.
\end{restatable}
\begin{proof}[Proof sketch.]
    Let $p$ be a point that continuously moves from $v_0$ to $v_m$ along the lower boundary chain $L$ and consider the point $q = p + \delta$. At $p = v_0$ we have $q = \delta \in Z$, and at $p = v_m$ we have $q \notin Z$, since the $x$-coordinate of $\delta$ is positive and $v_m$ is the rightmost point of $Z$. As $Z$ is convex and $q$ travels along a translation of $L$, $q$ intersects $Z$ exactly once (although it may intersect in a line segment instead of a single point). Thus, there exist points $p, q \in L$ such that $\delta = q - p$ (see \autoref{fig:two-fractional-generator-representation}). Each point $p$ between $v_j$ and $v_{j+1}$ on $L$ can be written as $p = \sum_{k=1}^j g_k + \mu g_{j+1}$ for some $\mu \in [0, 1]$, or equivalently as $p = \sum_{k=1}^m \lambda_k g_k$, where $\lambda_k = \big|[0, j+\mu] \cap [k-1,k]\big|$. Thus, $p$ can be represented by the interval $[0, j+\mu]$. Finally, we can obtain the interval $[\alpha, \beta]$ for $\delta$ by subtracting the intervals of $q$ and $p$.

    To compute the interval $[\alpha, \beta]$, note that we can find $p$ and $q$ by intersecting $L$ with its copy $L'$ translated by $\delta$. We compute this intersection using the prune-and-search technique of Kirkpatrick and Snoeyink~\cite{kirkpatrick1995tentative} in $O(\log m)$ time. Finally, we compute the intervals of $p$ and $q$ using a binary search, again in $O(\log m)$ time, which gives us $[\alpha, \beta]$ directly. 
\end{proof}

To construct the groups for a solution $(\Fam, \tau)$, we construct multiple groups for each generator $g_j$, as described in the proof of \autoref{lem:MLFT_zonotope_equivalence}. The number of groups per generator $g_j$ is equal to the number of distinct non-zero coefficients $\lambda_{ij}$ used for the difference vectors $\delta_i \in \Delta$. Using the representation of \autoref{lem:MLFT_2d_point_representation}, each difference vector $\delta_i$ has at most $2$ coefficients that are not in $\{0, 1\}$. This means that, in total over all generators $g_j$, we need to construct at most $m + 2n = O(n)$ groups.

If we explicitly write out the elements of each group, the total complexity may still be $O(n^2)$, as each group may contain up to $n$ elements. Instead, we store the groups implicitly. The representing intervals of \autoref{lem:MLFT_2d_point_representation} are sufficient for this. We can store these intervals in an interval tree and then each group can be explicitly constructed via a stabbing query in this interval tree. We now obtain the following result.

\begin{restatable}{theorem}{MLFTpolyAlgo}
\label{thm:MLFT_poly_algo}
An optimal two-dimensional MLFT solution with $O(n)$ groups can be computed in $O(n\log^2n)$ time and represented implicitly in $O(n)$ space.
\end{restatable}

\mypar{Higher dimensions.} In dimensions $d \geq 3$, not every centrally symmetric convex polytope is a zonotope, since every face of a zonotope must also itself be a zonotope. Hence, our construction in $2$ dimensions does not extend to higher dimensions. Instead, we use the algorithm by Guibas, Nguyen, and Zhang~\cite{guibas2003zonotopes} to compute a $(1 + \varepsilon)$-approximation of the min-length enclosing zonotope in $\Reals^d$, which runs in $O(n\varepsilon^{-(d-1)^2}+\varepsilon^{-O(d^2)})$ time. The resulting zonotope has $m = O(\varepsilon^{-(d-1)})$ generators. 

After computing the zonotope $Z$, we must again construct a valid corresponding solution~$(\Fam, \tau)$. The representative interval property of \autoref{lem:MLFT_2d_point_representation} no longer holds in higher dimensions, but we can still effectively bound the number of groups.

\begin{restatable}{lemma}{MLFTarbitraryDpointRepresentation}
\label{lem:MLFT_fractional_higherd}
    For every point $\delta$ in a zonotope $Z = \bigoplus^m_{j=1}[0,g_j] \subseteq \Reals^d$, we can choose coefficients $\lambda_j$ such that $\delta = \sum_{j=1}^m \lambda_j g_j$ and at most $d$ coefficients $\lambda_j$ are not in $\{0, 1\}$. These coefficients can be computed in $O(m)$ time.
\end{restatable}

Using the same group construction as in $\Reals^2$ based on the coefficients $\lambda_{ij}$, \autoref{lem:MLFT_fractional_higherd} implies that we need at most $m + d n$ groups in an optimal solution $(\Fam, \tau)$. We can compute all of the coefficients $\lambda_{ij}$ for all $\delta_i \in \Delta$ and generators $g_j$ in $O(n m)$ time. For each generator $g_j$, we additionally construct an ordered set of distinct coefficients $\lambda_{ij}$, where each element corresponds to a group in $(\Fam, \tau)$. These sets can be computed in $O(n \log n)$ time for all generators simultaneously by sorting all fractional coefficients and adding them in order to each generator. The total set of coefficients plus the ordered sets per generator form our implicit representation, and can be stored in $O(m n)$ space. When stored naively, each group of $(\Fam, \tau)$ can be constructed explicitly in $O(n)$ time. It is likely possible to build a more efficient data structure for sub-linear group extraction (e.g., using partition trees), but we do not explore this further here. For our final result, recall that $m = O(\varepsilon^{-(d-1)})$.  

\begin{restatable}{theorem}{MLFThigherDsolution}
    \label{thm:MLFT_higher_d_solution}
    For any fixed $d \geq 3$, MLFT in $\Reals^d$ admits an FPTAS that, for any $0 < \varepsilon \leq 1$, computes a $(1+\varepsilon)$-approximation in $O(n\varepsilon^{-(d-1)^2} + \varepsilon^{-O(d^2)} + n\log n)$ time. The resulting solution can be represented implicitly using $O(n \varepsilon^{-(d-1)})$ space.
\end{restatable}

\subsection{Unmatched Free Length}\label{sec:unmatchedFL}
We now focus on the unmatched version of MLFT, where the matching between the input point sets $A, B$ is not provided. In $\Reals^1$ the problem can be solved exactly, since the optimal matching between $A$ and $B$ is determined via the order of the points in $A$ and $B$. This result also extends to the MLHT~problem.

\begin{restatable}{theorem}{unmatchedOneDMLHT}
\label{thm:unmatched_1D_MLHT}
The optimal matching $\phi^*$ of unmatched MLFT and MLHT between two point sets $A, B \subset \Reals^1$ can be computed in $O(n\log n)$ time.
\end{restatable}

For any fixed dimension $d \geq 2$, we use the zonotope characterization to obtain both an efficient constant-factor approximation algorithm and a PTAS for MLFT in $\Reals^d$. 

Recall that in $\Reals^2$ the length of a zonotope is equal to half its perimeter. We can generalize this property to higher dimensions using the \emph{first intrinsic volume} $V_1$ of a convex body, which is a measure proportional to the mean width of the convex body. The first intrinsic volume is translation invariant, monotone under inclusion, and additive under Minkowski sums~\cite{hug2020lectures}. In $\Reals^2$ the first intrinsic volume is equal to half the perimeter of the convex shape. Furthermore, since $V_1$ is additive under Minkowski sums, for any zonotope $Z = \bigoplus_{j=1}^m [0, g_j]$ we get that $V(Z) = \sum_{j=1}^m V_1([0, g_j]) = \sum_{j=1}^m \|g_j\|$, which is exactly the length of $Z$. Thus, minimizing the length of an enclosing zonotope is equivalent to minimizing its first intrinsic volume.

Let $B^d(r)$ be the ball with radius $r$ in $\Reals^d$ and let $B^d = B^d(1)$ be the unit ball in $\Reals^d$. Since $B^d$ is a convex body, $V_1(B^d)$ is well-defined. We show that the MLFT of a minimum bottleneck matching between $A$ and $B$ in $\Reals^d$ achieves a $V_1(B^d)$-approximation of the optimal unmatched MLFT. The corresponding values of $V_1(B^d)$ for $2 \leq d \leq 5$ are $\pi$, $4$, $\frac{3 \pi}{2}$, and $\frac{16}{3}$, respectively. Combining this with our earlier results for matched MLFT and existing algorithms for Euclidean minimum bottleneck matching, we obtain the following result.

\begin{restatable}{theorem}{unmatchedMLFTzonoidapprox}
\label{thm:unmatched_MLFT_zonoid_approx}
    For any fixed $d \geq 2$ and $\varepsilon > 0$, we can compute a $(1+\varepsilon) V_1(B^d)$-approximation of the unmatched MLFT of $A$ and $B$ in $O(n^{2+o(1)} + n\varepsilon^{-(d-1)^2} + \varepsilon^{-O(d^2)})$ time. In $d = 2$, we can also compute a $\pi$-approximation in $O(n^{4/3+\gamma})$ time for any $\gamma > 0$.
\end{restatable}
\begin{proof}
    We first compute the minimum bottleneck matching $\phi^*$, which minimizes the length of the maximum difference $L^* = \max_{a\in A}\|\phi^*(a)-a\|$. For $d=2$, this can be computed in $O(n^{4/3+\gamma})$ time for any fixed $\gamma > 0$~\cite{cabello2024matching}. For fixed $d \geq 2$, we can perform a binary search over pairwise distances with perfect-matching tests, which takes $O(n^{2+o(1)})$ time~\cite{van2023deterministic}.
     
    Now consider the optimal MLFT of $A$ and $B$, and let $\Delta_\text{OPT}$ be its corresponding matched instance. There must be a $\delta \in \Delta_\text{OPT}$ such that $\|\delta\| \geq L^*$, so the length of the minimum enclosing zonotope of $\Delta_\text{OPT}^0$ must be at least $L^*$. Let $\Delta$ be the matched instance induced by $\phi^*$. Since $B^d(L^*)$ is a zonotope that contains $\Delta^0$, the minimum enclosing zonotope $Z$ of $\Delta^0$ has length at most $V_1(B^d) \, L^*$. This means that an optimal MLFT of $\Delta$ is a $V_1(B^d)$-approximation of the optimal unmatched MLFT of $A$ and $B$. 

    We can now apply \autoref{thm:MLFT_higher_d_solution} to matched instance $\Delta$ to obtain the first stated result. If $d=2$, then we can instead apply \autoref{thm:MLFT_poly_algo} and combine it with the $O(n^{4/3+\gamma})$-time matching algorithm to obtain the second result, since $V_1(B^2) = \pi$.   
\end{proof}

We can improve the approximation factor at the cost of computing the optimal matching, by optimizing the matching and the enclosing zonotope simultaneously. This results in a PTAS for the unmatched MLFT problem. This approach is inspired by the LP formulation used in~\cite{guibas2003zonotopes} to approximate min-length enclosing zonotopes in $\Reals^d$, which we also use in Section~\ref{sec:matchedFL}. Let $U = \{u_1, \ldots, u_k\}$ be a set of unit vectors in $\Reals^d$, such that each vector $v \in \Reals^d$ is within a bounded angle of some unit vector $u_j \in U$. Let $\mathcal{Z}_U$ be the set of zonotopes for which every generator is a scaled version of a vector in $U$, that is, $g_j = \rho_j u_j$ for some $\rho_j \geq 0$.  

\begin{restatable}{lemma}{unmatchedMLFTdirectionalApproxHigherD}
\label{lem:unmatched_MLFT_directional_approx_higherD}
    For any $\varepsilon > 0$, there exists a set of $O(\varepsilon^{-(d-1)})$ unit vectors $U \subset \Reals^d$ such that any zonotope $Z \subset \Reals^d$ can be enclosed in a zonotope $Z'\in \mathcal{Z_U}$ with $V_1(Z') \leq (1 + \varepsilon) V_1(Z)$.
\end{restatable}

Given a fixed set of $k$ unit vectors $U$, there are at most $O(k^{d-1})$ different facet normals that can occur for any zonotope $Z \in \mathcal{Z}_U$~\cite{guibas2003zonotopes}. Each facet induces a containment constraint for each point that must be enclosed by the zonotope $Z$, which is linear and depends only on the scaling factors $\rho_j$ and the center of the zonotope $c \in \Reals^d$. Further note that the length of a zonotope $Z \in \mathcal{Z}_U$ is simply $\sum_{j=1}^k \rho_j$. Thus, as the authors of~\cite{guibas2003zonotopes} show, the min-length enclosing zonotope $Z \in \mathcal{Z}_U$ of some point set $P \subset \Reals^d$ of size $n$ can be formulated as an LP with $d + k$ variables and $O(n k^{d-1})$ constraints.

We can use this LP formulation for the unmatched MLFT of $A$ and $B$ as follows. Let $B-A = \{b_i - a_j\mid b_i \in B \wedge a_j \in A\}$ be the set of all $n^2$ possible difference vectors. We know that the optimal matching of $A$ and $B$ induces a set of difference vectors $\Delta$ for the matched MLFT problem, where $\Delta \subset B-A$. Since the LP above has $d + k$ variables, there must be a subset of $d+k$ tight constraints that determine the optimal zonotope $Z$ for a given point set~$P = \Delta^0$. Instead of trying to determine the optimal matching between $A$ and $B$ directly, we simply determine which subset of the possible constraints become tight for the optimal zonotope. For each subset of tight constraints, we can determine the corresponding zonotope $Z$ and test whether the subset $X \subseteq B-A$ enclosed by $Z$ contains a perfect matching.      

\begin{restatable}{lemma}{MLFTfixedDirectionOptimization}
\label{lem:MLFT_fixed_direction_optimization}
    Fix a dimension $d \geq 2$ and a set $U$ of $k$ unit vectors spanning $\Reals^d$. For any two point sets $A$ and $B$ of size $n$, we can compute in $(n^2k^{d-1})^{O(k+d)}$ time a zonotope $Z \in \mathcal{Z}_U$ of minimum length that encloses a set $\Delta \subset B-A$ containing the difference vectors of a perfect matching between $A$ and $B$.
\end{restatable}
\begin{proof}[Proof sketch]
    Let $Z^* \in \mathcal{Z}_U$ be the min-length enclosing zonotope such that $\Delta = Z^* \cap (B-A)$ contains the difference vectors of a perfect matching between $A$ and $B$. $Z^*$ is completely determined by a set of $k+d$ equality constraints, where each constraint involves a vector $\delta \in \Delta$ and one of the $O(k^{d-1})$ possible facets of zonotopes in $\mathcal{Z}_U$. To find $Z^*$ we try all subsets of $k+d$ constraints out of the $O(n^2 k^{d-1})$ possible constraints, one for each combination of zonotope facet and element of $B-A$. For each subset of constraints we can determine the generators of $Z$ in $k^{O(d)}$ time and then test if $Z \cap (B-A)$ contains a perfect matching in $O(k n^2 + n^{2 + o(1)})$ time. This gives a total running time of $(n^2k^{d-1})^{O(k+d)}$, as claimed.
\end{proof}

We can combine \autoref{lem:MLFT_fixed_direction_optimization} with \autoref{lem:unmatched_MLFT_directional_approx_higherD} by setting $k = O(\varepsilon^{-(d-1)})$. We can then use the group construction of Section~\ref{sec:matchedFL} to construct a solution $(\Fam, \tau)$ from the resulting zonotope $Z$, which results in a PTAS for unmatched MLFT in any fixed dimension.

\begin{restatable}{theorem}{unmatchedMLFTPTAS}
\label{thm:unmatched_MLFT_PTAS}
    For any fixed dimension $d \geq 2$, unmatched MLFT in $\Reals^d$ admits a PTAS that, for any $0 < \varepsilon \leq 1$, computes a $(1+\varepsilon)$-approximation in $(\frac{n}{\varepsilon})^{O(\varepsilon^{-(d-1)})}$ time. The implicit solution can be stored in $O(n\varepsilon^{-(d-1)})$ space.
\end{restatable}

\section{Mapping with given (near-)hierarchical groups}
\label{sec:given} 

In the matched setting, minimizing length (MLGT) is polynomial-time solvable if a given superfamily $\SuperFam$ is given as part of the input \cite{PointSetMappings}. Yet, we show in the next section that minimizing cardinality (MCGT) is in fact NP-hard, as are both variants in the unmatched setting. Here, we focus on solving the matched MCGT problem when $\SuperFam$ exhibits structure. 

\begin{figure}[h]
    \centering
    \includegraphics[]{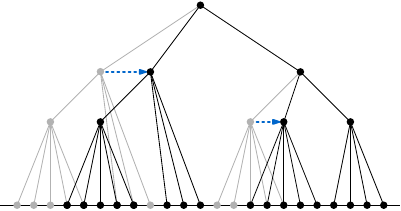}
    \caption{Translating groups in $\SuperFam$ (dashed arrows) corresponds to moving entire subtrees.}
    \label{fig:hierarchy}
\end{figure}

We first consider the case where $\SuperFam$ forms a hierarchy; this setting is also explored in~\cite{PointSetMappings} when optimizing for Length.
Group containment in $\SuperFam$ can then be represented by a forest, where each node represents the set induced by its subtree; see \autoref{fig:hierarchy}.

This problem is closely related to \emph{small parsimony} in phylogenetics \cite{fitch1971toward}, which, given a tree with labeled leaves, seeks a labeling of its internal nodes minimizing the number of edges connecting differently labeled nodes.
Hartigan \cite{hartigan1973minimum} solves the small parsimony problem in $O(nk)$ time, where $k$ is the alphabet size, but the problem is slightly different and $k$ may be as large as $n$ in our setting, so we develop a height-sensitive algorithm and an $O(n\log n)$-time algorithm.

If $\SuperFam$ consists of $[n]$ and all singleton groups, the optimal solution sets the root's translation to a vector of maximum multiplicity among the leaves (giving $\vec{0}$ one additional count).
This principle can be generalized to arbitrary hierarchies.
We assume that each point is present in a leaf group, and a leaf group contains points with equal difference vectors, such that a solution exists. 

\begin{figure}[h]
    \centering
    \includegraphics[]{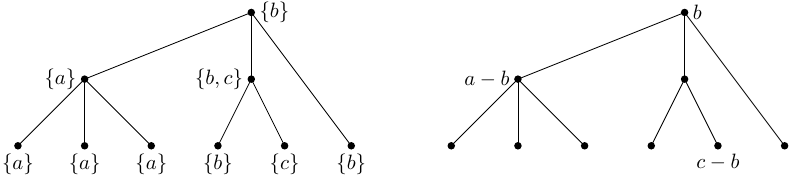}
    \caption{Example two-level hierarchy on six points with translation vectors indicated by letters. (left) Preferred vectors. (right) Minimum Cardinality solution.}
    \label{fig:preferredvectors}
\end{figure}

For each node $v$ in $T$, we define its set of \emph{preferred translations} $P(v)$ as follows; see also \autoref{fig:preferredvectors}.
If $v$ is a leaf corresponding to index $i$, then $P(v) = \{\delta_i\}$.
For internal $v$, $P(v)$ consists of all translations occurring in the maximum number of its children's preferred sets.

In a solution, all points in the subtree rooted at $v \in T$ undergo the translations of its strict ancestors. We call the sum of these translations the \emph{ancestral translation} of $v$. 

\begin{restatable}{theorem}{matchedgiventreecount}
\label{thm:matchedgiventreecount}
For any fixed dimension $d \geq 1$ and hierarchy $T$ of height $h$ representing $\SuperFam$, we can compute the MCGT on matched point sets in $\Reals^d$ in $O(d n \log n + nh)$ time and $O(n)$ space, or in $O(d n\log n)$ time and $O(n \log n)$~space.

\end{restatable}
\begin{proof}[Proof sketch]
We first compute each $P(v)$ in a postorder traversal. Then, in preorder, we set the translation of $v$ to $\vec{0}$ if its ancestral translation is in $P(v)$, and to an arbitrary vector from $P(v)$ minus the ancestral translation otherwise.
Sorting the vectors in $O(dn\log n)$ time lets us compute the $P(v)$ using index-based merging and the first running time follows.
For $O(dn \log n)$ time independent of~$h$, we use a partially-persistent~\cite{driscoll} dictionary data structure with ``just join''~\cite{blelloch} for merges; this comes at the cost of $\Theta(n\log n)$ space.
\end{proof}

We now extend this algorithm to a less restricted families $\SuperFam$, requiring only that it is closed under nonempty intersections. The strict subset relation $\subset$ induces a partial order on the groups. We interpret this partial order as a ``hierarchy'', defining parents, children, ancestors and descendants. In contrast to the laminar $\SuperFam$ of \autoref{thm:matchedgiventreecount}, a group may now have multiple parents: such \emph{multi-parent} groups break the above algorithm. We provide an additive approximation algorithm based on the number of these multi-parent nodes.

\begin{restatable}{theorem}{matchedgivenneartreecount}
\label{thm:matchedgivenneartreecount}
Let $\SuperFam$ be a given family of $N$ groups, where each nonempty intersection can be covered by its subsets in $\SuperFam$, and let $m$ be the number of multi-parent groups in $\SuperFam$. For any constant dimension $d \geq 1$, given the parent-child relations and ancestors of each multi-parent group, we can compute an additive $m$-approximation for matched MCGT in $O(N\log N + Nm)$ time.
\end{restatable}
\begin{proof}[Proof sketch]
First, we disconnect all multi-parent groups from their parents, prune subtrees without original leaves, and optimally solve the resulting hierarchies using \autoref{thm:matchedgiventreecount}. Subsequently, we reconnect the multi-parent groups in decreasing inclusion order, compensating for their restored ancestral translations. Depending on whether $\vec{0}$ is a preferred translation of a multi-parent group, only one of these steps can incur an additional translation compared to an optimal solution. This yields an additive $m$-approximation in $O(N\log N+Nm)$ time.
\end{proof}

\section{Complexity and approximability results}
\label{sec:complexity}

In this section we explore the computational complexity of the various problems in the extended framework. While the matched setting is largely covered by \cite{PointSetMappings}, it does not consider the Given variant for minimizing cardinality. The computational complexity of this problem, as well as both unmatched Given variants are settled by the theorem below.

\begin{restatable}{theorem}{givenishard}
\label{thm:givenishard}
Matched MCGT, unmatched MCGT and unmatched MLGT are NP-hard in~$\Reals^d$ for any $d \geq 1$, even if $\SuperFam$ includes a singleton group for all $i \in [n]$.
\end{restatable}

We now consider the Disjoint and Hierarchical constraints under the Cardinality objective. 
Every hierarchical solution admits a disjoint representation of equal cardinality \cite[Thm. 11]{PointSetMappings}, and every disjoint family is hierarchical. The equivalence holds for any fixed matching and thus extends to the unmatched setting. Hence, it suffices to give reductions for unmatched~MCDT.

\begin{restatable}{theorem}{unmatchedMCDTapproxHardness}
\label{thm:unmatched_MCDT_approx_hardness}
    Unmatched MCDT and MCHT are NP-hard to approximate within a factor of $c \log n$, for some constant $c > 0$, in $\Reals^d$ for any $d \geq 1$.
\end{restatable}
\begin{proof}[Proof sketch]
    We reduce from \textsc{Set Cover}, which is NP-hard to approximate within a factor $c'\log m$, for some constant $c'> 0$ \cite{dinur2014analytical}.
    For each element, we construct a gadget with a source, a sink, and a branch of consecutive points for every set containing it. Each set $S_i$ corresponds to a distinct difference $\delta_i$. We position the gadgets using a scaled Sidon set \cite{erdos1941problem} so that matching a source to another gadget induces a displacement unique to that~source.

    A set cover $C$ of size $k$ yields a matching by selecting, for each element $e_j$, a branch corresponding to some $S_i \in C$ containing it. Matching through this branch uses displacement~$\delta_i$ from the source to the first branch point, the common displacement 1 between consecutive branch points, and $-\delta_i$ from the last branch point to the sink. Unused branch points are matched, using displacement $0$. Thus, each selected set contributes at most two distinct nonzero displacement vectors, while all branches share the vector 1, giving at most $2k+1$ in total.
    Conversely, a matching using $s$ distinct nonzero displacements yields a cover of size at most $s$, by associating each source with a set identified by its displacement or by charging it a unique displacement. Hence, $k^* \leq \text{OPT}_{\text{MCDT}} \leq 2k^*+1$.

    Since the construction has $n = \text{poly}(m)$ points, a $\rho$-approximation for MCDT yields a $3\rho$-approximation for \textsc{Set Cover}, establishing the claimed hardness. 
\end{proof}

The reduction above also preserves the solution parameter up to a constant factor. A \textsc{Set Cover} solution of size $k$ yields an unmatched MCDT solution using at most $2k+1$ groups, while any MCDT solution using $s$ groups yields a \textsc{Set Cover} solution of size at most $s$. Consequently, an FPT $\alpha$-approximation for unmatched MCDT would yield a \mbox{$3\alpha$-approximation} for \mbox{$k$-\textsc{Set Cover}}. Because constant-factor approximation of parameterized \textsc{Set Cover} is \mbox{$W[2]$-hard~\cite{lin2023constant}}, we obtain the following result.

\begin{restatable}{theorem}{unmatchedMCDTwtwoHard}
\label{thm:unmatched_MCDT_W2hard}
    Unmatched MCDT and MCHT are $W[2]$-hard to approximate within any constant factor when parameterized by the number of groups, in $\Reals^d$ for any $d \geq 1$.
\end{restatable}

The above hardness results motivate the consideration of a simple approximation algorithm for the unmatched MCDT problem. A natural choice is the greedy algorithm that repeatedly selects a translation of maximum multiplicity. This is equivalent to the greedy algorithm for minimum-labeled perfect matching \cite{monnot2005labeled}: label each edge $(a, b)$ of the complete bipartite graph by the translation $b-a$.

Let $r$ be the maximum multiplicity of a label. For the general labeled problem, greedy has an approximation ratio of $\frac{r + H_r}{2}$, where $H_r$ is the $r$-th harmonic number; this bound is tight \cite{monnot2005labeled}. Since translation labels form a restricted class of edge labelings, the same upper bound applies to our unmatched MCDT problem. The following result shows that the leading constant $\frac{1}{2}$ is already tight for translations when $d=1$.

\begin{restatable}{theorem}{unmatchedMCDTgreedy}
\label{thm:unmatched_MCDT_greedy}
    For arbitrarily large $r$, there exists a one-dimensional unmatched MCDT and MCHT instance for which greedy has approximation ratio $\frac{r}{2}-O(\sqrt{r})$. 
\end{restatable}
\begin{proof}[Proof sketch]
    Fix an even integer $k \geq 4$, and let $r = {k\choose 2}$ and $\ell = \frac{k}{2}-1$. We construct $\ell$ layers, each containing $r$ gadgets corresponding to pairs of $k$ \emph{good} translations $c_1, \ldots, c_k$. Each gadget can be matched using its two good translations, but also admits a \emph{bad} translation~$g_h$, shared by all gadgets in layer $h$.

    A perfect matching using only the good translations gives $\text{OPT} \leq k$. However, each bad translation initially has multiplicity $r$, exceeding the multiplicity of $\ell(k-1)$ of every good translation. Greedy therefore selects all $\ell$ bad translations first. This leaves one unmatched source-target pair per gadget, each requiring a distinct translation. Consequently $\frac{\text{GREEDY}}{\text{OPT}} \geq \frac{\ell(r+1)}{k} = (\frac{1}{2}-\frac{1}{k})(r+1) = \frac{r}{2}- O(\sqrt{r})$, since $r = \Theta(k^2)$.
\end{proof}

We now consider the complexity of unmatched MCFT and MLHT. While the complexity of matched MCFT remains open, its \emph{monotone} variant, in which all input and output vectors must be nonnegative, is NP-hard for $d \geq 1$~ \cite[Thm.~13]{PointSetMappings}. Similarly, matched MLHT is NP-hard for $d \geq 2$~ \mbox{\cite[Thm.~8]{PointSetMappings}}. By enforcing a matching, we extend both hardness results to the unmatched setting, obtaining the following~results.

\begin{restatable}{theorem}{unmatchedMCFTNPhard}
\label{thm:unmatched_MCFT_NPhard}
Monotone unmatched MCFT is NP-hard in $\Reals^d$ for any $d \geq 1$.
\end{restatable}

\begin{restatable}{theorem}{unmatchedMLHTNPhard}
\label{thm:unmatched_MLHT-NPhard}
The unmatched MLHT problem is NP-hard in $\Reals^d$ for any $d \geq 2$.
\end{restatable}

Finally, we establish NP-hardness for unmatched Minimum Length Disjoint Transformation (MLDT) via a reduction from 3-\textsc{SAT}.

\begin{restatable}{theorem}{unmatchedMLDTNPhard}
\label{thm:unmatched_MLDT-NPhard}
Unmatched MLDT is NP-hard in $\Reals^d$ for any $d \geq 1$.
\end{restatable}

\section{Metric properties}
\label{sec:metrics}
The framework variants induce natural distance measures between point sets of equal cardinality. We explore the metric properties of each variant. In the matched setting, we consider $A = B$ if and only if $a_i = b_i$ for all $i\in [n]$. For the Given constraint, we additionally assume that the same family $\SuperFam$ is provided for every pair of matched point sets.

 All considered matching distances satisfy $d(A, B) = 0$ if and only if $A = B$, since $A \neq B$ requires at least one nonzero translation. Symmetry follows by negating all translation vectors, except for the unmatched Given variants, where reversing a transformation may require groups not contained in $\Fam$. For the remaining variants, it suffices to consider the triangle inequality: $d(A, C) \leq d(A, B)+d(B, C)$. For non-metrics, we additionally consider the smallest factor $\alpha_n$ such that $d(A, C)\leq \alpha_n(d(A, B)+d(B, C))$ for all point sets of size $n$. 

 \begin{restatable}{theorem}{metrics}
    \label{thm:metrics}
     The following variants induce metrics: matched MCGT and MLGT, matched and unmatched MCFT, MLFT in $\Reals^d$, and matched and unmatched MLHT in $\Reals$. 
 \end{restatable}
\begin{proof}[Proof sketch]
    For the matched Given and Free variants, composing optimal transformations from $A$ to $B$ and from $B$ to $C$ preserves the group constraints, with cost at most the sum of both solutions. For unmatched MCFT and MLFT, we compose the matching and map the groups of the second transformation back to $A$. Thus, the triangle inequality holds.

    For matched and unmatched, equivalence to Euclidean Steiner trees gives $d(A, B) = \max(\Delta_{AB} \cup \{0\}) - \min(\Delta_{AB} \cup \{0\})$. Composing matchings where necessary, the displacements from $A$ to $C$ are pairwise sums of those from $A$ to $B$ and $B$ to $C$. Since the span of these sums is at most the sum of the individual spans, the triangle inequality follows.
\end{proof}

 \begin{restatable}{theorem}{nonmetrics}
    \label{thm:nonmetrics}
     For both the matched and unmatched variants $\alpha_n = \Omega(n)$ for MLDT, $\alpha_n = \Omega(\sqrt n)$ for MCDT and MCHT, and $\alpha_n = \Omega(\sqrt n)$ for MLHT in $d \geq 2$.
 \end{restatable}

\section{Conclusion}
\label{sec:conclusion}
We have studied the algorithmic complexity of the grouped point-set transformation framework of~\cite{PointSetMappings}, extending it from matched to unmatched point sets. By linking unconstrained grouping to enclosing zonotopes, we obtained greatly improved algorithms and approximation guarantees. 
We established new complexity and approximation results for the prescribed groups setting, and for all unmatched variants. Results for unmatched transformations further extend to instances with more target points than source points, that may remain unused. Finally, we characterized which induced measures are metrics.



\bibliography{paper}

\section*{AI statement}
The main ideas for the reductions in \cref{thm:unmatched_MCDT_approx_hardness,thm:unmatched_MCDT_W2hard}, and for the lower bound construction in \cref{thm:unmatched_MCDT_greedy}, are obtained using AI (GPT-6 Sol). All writing is done by the authors, and the authors take complete responsibility for all results.

\clearpage
\appendix

\section{Proofs for \autoref{sec:zonotopes}: Zonotope-based methods}

\MLFTminperzonotope*
\begin{proof}
    Let $Z$ be a zonogon with center $c$ containing $P$, and let $H = \text{CH}(P)$. By convexity, $H \subseteq Z$. Since $Z$ is centrally symmetric about $c$, we also have $2c-H \subseteq Z$. Therefore $Z(c) = \text{CH}(H\cup(2c-H))\subseteq Z$. As the perimeter is monotone under inclusion for planar convex sets, $\text{per}(Z(c)) \leq \text{per}(Z)$. Thus, for any fixed center $c$, $Z(c)$ is a min-perimeter enclosing zonogon with that center. Minimizing its perimeter over all centers therefore yields a globally optimal zonogon.
     
    Observe that $2c-H = (-H)+2c$. Thus, minimizing $\text{per}(Z(c))$ is equivalent to finding a translation $t = 2c$ minimizing $\text{per}(\text{CH}(H \cup (-H+t)))$.

    We compute $H = \text{CH}(P)$ in $O(n \log n)$ time and apply the algorithm from~\cite[Theorem 5]{ahn2012aligning} to the convex polygons $H$ and $-H$, obtaining an optimal translation $t^*$ in $O(n\log^2 n)$ time. The resulting zonogon $Z(t^*/2)$ is therefore a min-perimeter zonogon enclosing $P$. 
\end{proof}

\begin{figure}[h]
        \centering
        \includegraphics[page=2]{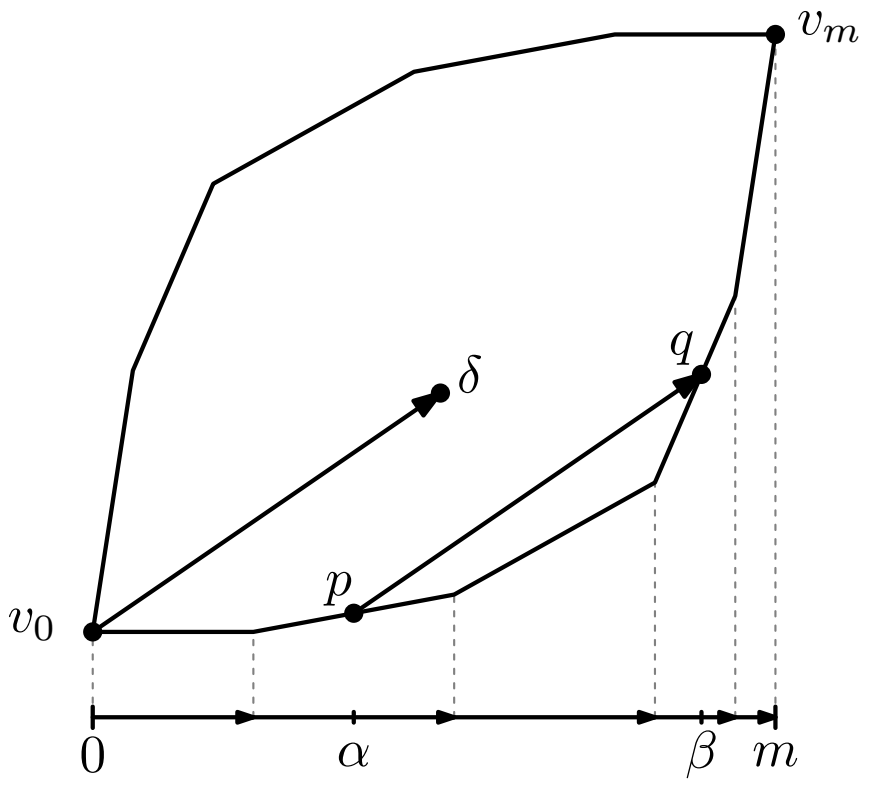}
        \caption{Point $\delta \in Z$ represented by the interval $[\alpha, \beta] \subseteq [0, m]$ for points $p, q \in L$ with $\delta = q-p$.}
        \label{fig:two-fractional-generator-representation-appendix}
\end{figure}

\MLFTtwodpointrepresentation*
\begin{proof}
    Recall that we assume without loss of generality that the leftmost vertex $v_0$ of $Z$ is at the origin, and that all generators $g_1, \ldots, g_m$ have strictly positive $x$-coordinates. The generators are ordered counterclockwise by angle, such that the consecutive vertices $v_j = \sum_{k=1}^j g_k$, $0\leq j\leq m$, form the lower boundary chain $L$ of $Z$. 

    We first show that for every $\delta \in Z$, there exist points $p, q \in L$ such that $\delta = q-p$. Let $p$ be a point that continuously moves from $v_0$ to $v_m$ along $L$ and consider the point $q = p + \delta$. At $p = v_0$, we have $q = \delta \in Z$, and hence $q$ lies on or above $L$. By central symmetry of $Z$, when $q$ reaches the $x$-coordinate of $v_m$, it lies on or below $v_m$. By continuity, $q$ must therefore intersect $L$ during this movement. Thus there exist points $p, q \in L$ such that $\delta = q-p$ (see \autoref{fig:two-fractional-generator-representation-appendix}).

    Each point $p$ between $v_j$ and $v_{j+1}$ on $L$ can be written as $p = \sum^j_{k=1} g_k + \mu g_{j+1}$ for some $\mu \in [0, 1]$, or equivalently as $p = \sum^m_{k=1}\lambda_k g_k$, where $\lambda_k = |[0, j+\mu] \cap [k-1, k]|$. Thus, $p$ can be represented by the interval $[0, j+\mu]$. Let $[0, \alpha]$ and $[0, \beta]$ by the intervals representing $p$ and $q$, respectively. Since $\delta = q-p$ and $\alpha \leq \beta$, subtracting their generator coefficients yields $\delta = \sum^m_{k=1} \lambda_k g_k$, where $\lambda_k = |[\alpha, \beta] \cap [k-1, k]|$. Hence, $[\alpha, \beta]$ is a representing interval for $\delta$.
    
    To compute the interval $[\alpha, \beta]$, note that we can find $p$ and $q$ by intersecting $L$ with its copy $L'$ translated by $\delta$. If $\delta = 0$, we simply return $[0, 0]$. Otherwise, following Kirkpatrick and Snoeyink \cite{kirkpatrick1995tentative}, we apply a shear transformation, making $\delta$ horizontal. By convexity, the transformed chains each consist of a decreasing and increasing subchain, possibly separated by a horizontal segment. We identify these subchains in $O(\log m)$ time by binary searching over the generator slopes. If the horizontal segment of the transformed chains overlap, we directly obtain an intersection point. Otherwise, since the transformed points $p$ and $q$ must have equal $y$-coordinate, we can restrict the search to the increasing subchain of the transformed $L$ and the decreasing subchain of the transformed $L'$. We compute their intersection using the prune-and-search technique of Kirkpatrick and Snoeyink \cite{kirkpatrick1995tentative} in $O(\log m)$ time, transforming each accessed vertex in constant time.

    Finally, we recover $q$ using the inverse shear transformation and obtain $p = q - \delta$. We compute the intervals representing $p$ and $q$ using binary search, again in $O(\log m)$ time, which gives us $[\alpha, \beta]$ directly. 
\end{proof}

\MLFTpolyAlgo*
\begin{proof}
    We first compute a min-perimeter enclosing zonogon $Z$ in $O(n \log^2 n)$ time using \autoref{thm:MLFT_min_per_zonotope}. Since $Z$ is the convex hull of $O(n)$ points, it has $m = O(n)$ generators.

    By \autoref{lem:MLFT_2d_point_representation}, representing intervals for all $n$ difference vectors in $\Delta$ and the origin can be computed in $O(m+n\log m) = O(n\log n)$ time, including the construction of the lower boundary chain. 
    Subtracting the origin's generator coefficients gives $\delta_i = \sum^m_{j=1}(\lambda_{ij} - \lambda_{0j})g_j$.

    Following \autoref{lem:MLFT_zonotope_equivalence}, we split each generator segment into $[0, -\lambda_{0j}g_j]\oplus[0, (1-\lambda_{0j})g_j]$ and apply the nested-grouping construction. This realizes all difference vectors with optimal total translation length$\sum^m_{j=1}\|g_j\|$.

    Since each representing interval yields at most two fractional coefficients, and each distinct fractional coefficient introduces at most one additional group, the total number of groups is $2(n+1)+m = O(n)$ groups. The relevant coefficient thresholds can be collected directly from the representing intervals and stored in $O(n\log n)$ time.

    To represent the solution implicitly, we store the representing interval of each difference vector and the origin, requiring $O(1)$ space per interval. Each group is represented by its generator index and two consecutive coefficient thresholds, which determine its translation and membership condition. Thus, the representing intervals and the $O(n)$ groups require $O(n)$ space.
\end{proof}

\MLFTarbitraryDpointRepresentation*
\begin{proof}
    We first compute a valid generator representation of $\delta$ by solving the following separable convex quadratic program:
    \begin{equation*}
        \begin{split}
            \text{minimize} \quad & \sum^m_{j=1}\lambda_j^2 \\
            \text{subject to} \quad & \sum^m_{j=1}\lambda_j g_j = \delta, \\
            & \lambda_j \in [0, 1] \quad \forall j\in[m]
        \end{split}
    \end{equation*}

    Since $\delta \in Z$, a feasible solution exists. As the program only has $d$ linear equality constraints, the algorithm of Megiddo and Tamir \cite{MEGIDDO1993203} computes such a solution in $O(m)$ time for fixed $d$.

    Once we have an initial representation with more than $d$ fractional coefficients, we can reduce the number of fractional coefficients as follows. We select $d+1$ corresponding generator indices. Since these generators are linearly dependent, we use Gaussian elimination to compute a linear combination of these generators that sums to zero, with coefficients $\alpha_j$. We can then adjust each selected coefficient $\lambda_j$ by $\mu\alpha_j$ without changing the represented point $\delta$. We increase $\mu$ from zero until one selected coefficient reaches $0$ or $1$, while keeping all coefficients in $[0, 1]$.

    With fixed $d$, each adjustment takes $O(1)$ time. By maintaining indices of the remaining fractional coefficients, we select the next $d+1$ coefficients without scanning all generators again. At most $O(m)$ adjustments are required, resulting in at most $O(m)$ time, to obtain the desired representation.
\end{proof}        

\MLFThigherDsolution*
\begin{proof}
    We start by constructing a $(1+\varepsilon)$-approximate min-length zonotope $Z$ with $m = O(\varepsilon^{-(d-1)})$ generators in $O(n\varepsilon^{-(d-1)^2} + \varepsilon^{-O(d^2)})$ time using the algorithm of \cite{guibas2003zonotopes}, with its approximation parameter scaled appropriately to obtain the desired factor.

    By \autoref{lem:MLFT_fractional_higherd}, we compute the at most $d$ fractional coefficients for each point in $O(m)$ time, which takes $O(mn)$ time in total for all difference vectors. With the generator coefficients we can construct the implicit group representation in $O(nm+n\log n)$ time. For $d \geq 3$, the terms involving $nm$ are dominated by the zonotope construction time. By substituting $m = O(\varepsilon^{-(d-1)})$, we get a running time of $O(n\varepsilon^{-(d-1)^2} + \varepsilon^{-O(d^2)} + n\log n)$.

    The generator coefficients require $O(nm)$ space, while the group descriptions and translations require $O(n+m)$ space. Thus, the implicit group/translation representation requires $O(n \varepsilon^{-(d-1)})$ space.

    The group translations realize all difference vectors and their lengths are at most the sum of the generator lengths of $Z$. By equivalence between MLFT and min-length enclosing zonotopes, the resulting solution is a $(1+\varepsilon)$-approximation.
\end{proof}

\unmatchedOneDMLHT*
\begin{proof}
    Let span($X$) $ = \max_i x_i - \min_i x_i$ be the \emph{span} of a collection $X = \{x_1, \ldots, x_n\}$  of real numbers, and let $\Delta = \{\delta_1, \ldots, \delta_n\}$ be a collection of reals that corresponds to a matching $\phi: A \rightarrow B$; recall that $\delta_i = \phi(a_i) - a_i$. The authors of \cite{PointSetMappings} showed that the MLHT and MLFT of $\Delta$ in $\Reals$ are exactly span($\Delta \cup \{0\})$. Thus, it suffices to compute a matching that minimizes this span.

    Let $A$ and $B$ be sorted such that $a_i \leq a_{i+1}$ and $b_i \leq b_{i+1}$ for all $1 \leq i < n$. We claim that an optimal matching is obtained by matching $a_i$ to $b_i$ for all $i \in [n]$. Consider any matching $\phi$ such that there are two matched pairs $\phi(a_i)$ = $b_p$, $\phi(a_j) = b_q$, where $i < j$ and $p > q$. Let $x = b_p - a_i$ and $y = b_q - a_j$ be the corresponding difference values. After swapping the assignments, these values become $x' = b_q - a_i$ and $y' = b_p - a_j$. Since $a_i \leq a_j$ and $b_q \leq b_p$, we have that $y \leq x' \leq x$ and $y \leq y' \leq x$, so both $x'$ and $y'$ lie within between $x$ and $y$. Therefore, replacing $x, y$ by $x', y'$ does not increase the maximum nor decrease the minimum value in $\Delta \cup \{0\}$, respectively. Thus, span($\Delta \cup \{0\}$) does not increase.

    By repeatedly swapping assignments of points, we obtain a matching that preserves the order of points in $A$ and $B$ without increasing the span. This matching pairs $a_i$ with $b_i$ for all $i \in [n]$, and is therefore optimal. This matching can trivially be computed in $O(n\log n)$ time by sorting $A$ and $B$.
\end{proof}

\unmatchedMLFTdirectionalApproxHigherD*
\begin{proof}
    Following the construction of Guibas, Nguyen and Zhang \cite{guibas2003zonotopes}, we tessellate the unit sphere $S^{d-1}$ and select a set $S = \{u_1, \ldots, u_s\}$ of $s = O(\varepsilon^{-(d-1})$ unit direction such that every unit vector $w$ satisfies $\|w - u_i\| \leq \varepsilon/d$ for some $u_i \in S$. Let $e_1, \ldots, e_d$ denote the coordinate unit vectors, and set $U = S\cup \{e_1, \ldots, e_d\}$. Thus, $|U| \leq s + d = O(\varepsilon^{-(d-1)})$ for fixed $d$.

    Consider any zonotope $Z = v + \bigoplus^m_{j=1}[0, g_j]$. Equivalently, writing $c = v+\frac{1}{2}\sum^m_{j=1}$ for its center, we have $Z =c + \bigoplus^m_{j=1}[-\frac{g_j}{2}, \frac{g_j}{2}]$.
    We use this centered representation to express the approximation error symmetrically around the origin.
    For each nonzero generator $g_j$, we choose a direction $u_{ij} \in S$ such that $ \|\frac{g_j}{\|g_j\|}-u_{ij}\| \leq \varepsilon/d$. We approximate $g_j$ by $g'_j = \|g_j\|u_{ij}$, which introduces an error of $r_j = g_j - g'_j$, satisfying $\|r_j\| \leq \frac{\varepsilon}{d}\|g_j\|$. Consequently $\sum^m_{j=1}\|r_j\| \leq \frac{\varepsilon}{d}V_1(Z)$.

    Since $g_j = g'_j + r_j$, we have $Z \subseteq c+ \bigoplus^m_{j=1}[-\frac{g'_j}{2}, \frac{g'_j}{2}] \oplus \bigoplus^m_{j=1}[-\frac{r_j}{2},\frac{r_j}{2}]$. Every point in the final Minkowski sum $\bigoplus^m_{j=1}[-\frac{r_j}{2},\frac{r_j}{2}]$ has coordinates bounded in absolute value by $\frac{1}{2} \sum^m_{j=1}\|r_j\|\leq \frac{\varepsilon}{2d}V_1(Z)$. Thus, this sum is contained in the axis-aligned cube $[-\frac{\varepsilon V_1(Z)}{2d}, \frac{\varepsilon V_1(Z)}{2d}]^d$.

    This cube itself is a zonotope generated by $d$ axis-aligned segments along $e_1, \ldots, e_d$, each of length $\frac{\varepsilon}{d}V_1(Z)$. Replacing the error segments by this cube and combining parallel generators therefore yields an enclosing zonotope $Z'\in \mathcal{Z}_U$.

    By additivity of the first intrinsic volume, $V_1(Z') \leq \sum^m_{j=1}\|g'_j\| + \varepsilon V_1(Z) = (1+\varepsilon)V_1(Z)$. This proves the Lemma.
\end{proof}

\MLFTfixedDirectionOptimization*
\begin{proof}
    Let $U = \{u_1, \ldots, u_k\}$ denote the prescribed unit directions.
    We represent a zonotope $Z \in \mathcal{Z}_U$ by its center $c \in \Reals^d$ and generator lengths $\rho_1,\ldots, \rho_k \geq 0$: $Z(c, \rho) = c+\bigoplus^k_{j=1}[-\frac{\rho_j}{2}u_j, \frac{\rho_j}{2}u_j]$.

    Every facet normal is perpendicular to $d-1$ linearly independent prescribed directions, as observed by Guibas, Nguyen and Zhang \cite{guibas2003zonotopes}. Hence, there is a set $H$ of $O(k^{d-1})$ possible unit facet normals, including both orientations. For any $h \in H$, the extent of $Z(c, \rho)$ in direction $h$ equals $\langle h, c\rangle + \frac{1}{2} \sum^k_{j=1} \rho_j|\langle h, u_j\rangle |$, where $\langle \cdot,\cdot\rangle$ denotes the inner product. Consequently, a point $\delta \in \Reals^d$ belongs to $Z(c, \rho)$ if and only if $\langle h, \delta - c\rangle \leq \frac{1}{2} \sum^k_{j=1} \rho_j|\langle h, u_j\rangle |$ for every $h \in H$. These inequalities are linear in the $k+d$ variables consisting of $c$ and the generator lengths~$\rho_j$.

    For a fixed perfect matching $\phi$, let $\Delta$ denote its difference vectors. Minimizing $\sum_j\rho_j$, subject to containment of $\Delta$ and the origin and to $\rho \geq 0$, therefore yields a linear program in $k+d$ variables. Since the origin must be contained in the zonotope, we have $\|c\| \leq \frac{1}{2}\sum^k_{j=1}\rho_j$. Thus, bounding the objective also bounds all variables, and an optimal solution exists at a vertex of the feasible polyhedron. Such a vertex is determined by $k+d$ linearly independent tight constraints.

    We now enumerate candidate optimal zonotopes over all possible matchings. Every constraint that can be tight belongs to a collection of $O(n^2k^{d-1})$ inequalities, obtained from the $n^2$ possible difference vectors, the origin, and the nonnegative constraints $\rho_j \geq 0$. We enumerate all subsets of $k+d$ constraints and solve the corresponding linear systems. For each candidate zonotope, we verify that its generator lengths are nonnegative, that it contains the origin, and that the bipartite graph containing an edge $(a_i, b_j)$ whenever $b_j - a_i \in Z$ admits a perfect matching.

    The enumeration includes an optimal LP vertex for an optimal matching. Hence, selecting the feasible candidate with minimum total generator length yields an optimal zonotope.

    There are at most  ${O(n^2k^{d-1})\choose k+d}=(n^2k^{d-1})^{O(k+d)}$ candidate systems. Each can be solved and tested in polynomial time, using \cite{van2023deterministic} for the perfect matching test. Thus, the total running time is $(n^2k^{d-1})^{O(k+d)}$.
\end{proof}    

\unmatchedMLFTPTAS*
\begin{proof}
    By \autoref{lem:unmatched_MLFT_directional_approx_higherD}, we can construct a set $U$ of $k = O(\varepsilon^{-(d-1)})$ directions such that an optimal unmatched MLFT zonotope can be enclosed by a zonotope $Z'\in \mathcal{Z}_U$ with length at most $(1+\varepsilon)$OPT.

    By \autoref{lem:MLFT_fixed_direction_optimization}, we can compute a minimum-length zonotope $Z \in \mathcal{Z}_U$ containing the origin and the difference vectors of some perfect matching in $(n^2k^{d-1})^{O(k+d)} = (\frac{n}{\varepsilon})^{O(\varepsilon^{-(d-1)})}$ time. Since $Z'$ is feasible, we have $\text{len}(Z) \leq (1+\varepsilon)$OPT.

    Using the generator representation of the origin and difference vectors of the resulting matching, we construct the corresponding groups and translations as in \autoref{sec:matchedFL}, without increasing the total length. Computing these representations and groups takes polynomial time in $n$ and $k$, which is dominated by the preceding optimization. The resulting implicit solution requires $O(nk) = O(n\varepsilon^{-(d-1)})$ space.
\end{proof}
 
\section{Proofs for \autoref{sec:given}: Mapping with given (near-)hierarchical groups}

\matchedgiventreecount*
\begin{proof}[Proof of correctness.]
Given an ancestral translation, let the \emph{cost} of a node $v$ be the minimum number of group translations required in its subtree.
Hence, the objective is to minimize the cost of the root for ancestral translation $\vec{0}$ -- it has no ancestors.

We show that for any node $v\in T$, its own cost (that is, for aligning itself and its subtree) is minimized if $t\in P(v)$, and this cost can be attained by setting $v$'s translation to $\vec{0}$;
if $t\notin P(v)$ instead, it is optimal to take an arbitrary $p\in P(v)$ and set $v$'s translation to $p-t$ so that as many of its children receive an ancestral translation they prefer.
The latter case costs exactly $1$ more than if $t$ were in $P(v)$.

We use induction on the height of the subtree rooted at $v$.
For a leaf node, there is a single preferred translation $p\in P(v)$.
If the ancestral translation $t = p$, the subtree has cost $0$.
Otherwise, a translation is necessary to put $v$ in the correct position, and this costs 1.

For an internal node $v$ with $K$ children, suppose a translation $p$ is preferred by $k \leq K$ children. By induction, these $k$ children attain their minimum cost if they receive that ancestral translation, while each of the remaining $K-k$ children costs exactly 1 more. Hence the total child cost is the sum of their minimum cost plus $K - k$, which is minimized precisely for $p \in P(v)$.
\end{proof}
\begin{proof}[Proof of $O(dn\log n + nh)$ runtime bound.]
The algorithm first computes all preferred translation sets $P(v)$ in a postorder traversal, then assigns a concrete translation to each node (per the correctness proof above) in a preorder traversal.
Note that any element $P(v)$ is in fact one of the vectors $\delta_i \in \Delta$, and each $\delta_i$ appears at most $h$ times since it can only be part of $P(v)$ for nodes on the path from its leaf to the root.
Therefore, a leaf's vector is processed at most $h$ times across the whole tree, giving a time bound of $O(nh)$ if each occurrence can be handled in constant time.
This can be achieved using $O(dn\log n)$-time preprocessing: sort~$\Delta$ using $O(d)$ time per comparison, arbitrarily but so that duplicate values become adjacent, then assign unique integer identifiers in the range $[n]$ to the distinct~$\delta_i$.
Call these the \emph{labels}; they can be translated back to translation vectors at the end of the algorithm.
The $P(v)$ can then be computed efficiently as follows.

Represent each $P(v)$ as a linked list.
For leaves, $P(v)$ is the singleton with the corresponding label.
For internal nodes, we do the following, after once allocating an array of $n$ integers and initializing it to all zeroes; call it the \emph{accumulator} array.

For an internal node $v$, iterate over its children, and for each child iterate over its preferred labels: increment the corresponding element of the accumulator array.
During this nested iteration, we maintain the maximum value of the accumulator array.
Next, we iterate a second time.\footnote{The goal this time is to efficiently iterate over the nonzero elements of the accumulator array: note that there is not enough time to simply scan and reset the entire array at every node.}
This time we set the element of the accumulator array to zero, and if the label's value in the accumulator array matched the maximum value, we add that label to $P(v)$.
This ensures that each maximum-occurrence label is added to $P(v)$ exactly once and that the accumulator array resets to all zeroes after processing the node, and can therefore be reused.

In this manner, processing a single preferred label of a child takes constant time, and processing an internal node thus takes time proportional to the total number of labels of its children, demonstrating the $O(nh)$ runtime bound after $O(dn\log{n})$ preprocessing time.
\end{proof}
\begin{proof}[Proof of $O(dn\log n)$ runtime bound with $O(n\log n)$ space.]

For this runtime bound, with space increased to $O(n\log n)$, we implement the same preferred translation-based algorithm, but represent the sets $P(v)$ using a dictionary data structure with the following properties.
For notational convenience, we do the analysis with $O(1)$-time comparisons; the full runtime adds a factor $O(d)$.
\begin{itemize}
    \item It represents a multiset by mapping preferred translations to an integer Count.
    \item As a baseline, it uses a partially-persistent balanced binary search tree with $O(\log n)$-time operations, such as a persistent red-black tree~\cite{driscoll}. The partial persistence means we can keep a read-only reference to old states of the data structure, and this is what increases the space requirement.
    \item It augments the search tree with a MinCount attribute using standard techniques, at constant-factor overhead in space and time: this gives the minimum Count that occurs in each subtree.
    \item It uses ``just join'' for union and intersection~\cite{blelloch} to achieve the following runtime when combining two dictionaries of size $a$ and $b$ with $a\leq b$: $O(a\log(\frac{b}{a}+1))$.
\end{itemize}
These properties can be achieved simultaneously since the techniques do not interfere.

Again, we first build the $P(v)$ for each node in a postorder traversal.
Recall that for the second phase of the algorithm, we need all these sets to be available in a preorder traversal of the tree.
That is the purpose of the partially persistent data structure: after handling a node on the way up, we keep a reference to that state of its data structure.
This allows parents to do ``just join'' merges in the stated time by potentially reusing parts of the dictionaries.

A leaf node creates a dictionary and gives its own required translation Count one.
For internal nodes, first consider the simplified case of a binary tree.
Let $v$ be an internal node with children $a$ and $b$.
If there is a mutually preferred translation, then $P(v)=P(a)\cap P(b)$; if there is not, $P(v)=P(a)\cup P(b)$.
Therefore, take the intersection, or if that is empty, take the union instead; both can be done in $O(m\log(\frac nm+1))$ time.
Note that $|P(v)|\leq n(v)$: an internal node has at most as many preferred vectors as its subtree has leaves.
Therefore the runtime at node $v$ is $O(n(a)\log(\frac{n(b)}{n(a)}+1)) = O(\log\binom{n(a)+n(b)}{n(a)})$.
Over the entire tree, this sums to $O(n\log n)$ by telescoping factorials; cf. Brown and Tarjan~\cite{brownTarjanMerging}.

Finally, consider an internal node $v$ of higher degree.
We first merge all child dictionaries, where the merge procedure uses the Count field to add up how many dictionaries contain each particular value.
During these merges, we keep track of MaxCount, the maximum Count in the resulting dictionary.
(This is easy, since it does not decrease during merges.)
The remaining work is to remove all elements from the dictionary whose Count does not match this maximum: they are not in $P(v)$.
Call such elements \emph{dominated}.
We can find and delete a dominated element in $O(\log n)$ time, or conclude that none exist, by recursively going down the search tree into an arbitrary child whose MinCount is too low until we find a dominated element, then delete it using the dictionary operations; if the root has MinCount equal to MaxCount, then there are no dominated elements and we take a snapshot of the data structure since it now correctly represents $P(v)$.
We can charge this work of deleting dominated elements to the $n$ leaves of the hierarchy $T$: going up the hierarchy, its translation vector either disappears by getting merged, or by being deleted as a dominated element.
Hence there are only $O(n)$ such deletions, for a total runtime of $O(n\log n)$.
\end{proof}

\matchedgivenneartreecount*
\begin{proof}
We use the following terminology to refer to relations between groups in the given family $\SuperFam$ of groups.
Consider two groups $G_c, G_p \in \SuperFam$. If $G_c \subset G_p$, we call $G_p$ an \emph{ancestor} of $G_c$ and $G_c$ a \emph{descendant} of $G_p$. If $G_c \subset G_p$ and there is no group $G' \in \SuperFam$ with $G_c \subset G' \subset G_p$, we call $G_p$ a \emph{parent} of $G_c$ and $G_c$ a \emph{child} of $G_p$. A \emph{root} is a group with no ancestors, and a \emph{leaf} is a group with no descendants.

    Our algorithm consists of two steps: a \emph{disconnect} and \emph{reconnect} step. In the disconnect step, we partition $\SuperFam$ into a set of hierarchies by removing all parent-child relations between multi-parent groups and their parents. For each resulting hierarchy that contains a leaf of $\SuperFam$, we
    compute an optimal solution using the algorithm from \autoref{thm:matchedgiventreecount}. All remaining groups, including pruned groups, are assigned zero translations. As the hierarchies contain~$N$ groups in total, computing their solution takes in $O(N\log N)$ time.

    In the reconnect step, we process the multi-parent groups in decreasing inclusion order, such that each group is processed after all its ancestors. For each multi-parent group $G$, we compute its ancestral translation and subtract it from the translation assigned to $G$ in the disconnect step. This maintains the total translation of $G$ and its descendants that were computed in isolation in the disconnected hierarchy. Consequently, every original leaf receives its required translation. Using the given ancestor relation, this takes $O(N)$ time per multi-parent group.

    Note that our assumption on $\SuperFam$ that each nonempty intersection is covered by its subsets is necessary to ensure that the solution computed is correct.
    Suppose groups $G_1, G_2 \in \SuperFam$ have a nonempty intersection. The
    translations for each of $G_1$ and $G_2$ cause the points of
    $G_1 \cap G_2$ to be translated. However, if $G_1 \cap G_2$ is not covered by
    subsets (that is, there is no set of groups whose union is exactly the intersection), there is no way to adjust the translation of $G_1 \cap G_2$ independently, which may be necessary.
    
    As only multi-parent nodes have more than one parent, there are $O(N+Nm)$ parent-child relations. Constructing the hierarchies and computing the decreasing inclusion order thus takes $O(N+Nm)$ time. The total running time is thus $O(N\log N + Nm)$.

    \mypar{Approximation guarantee.} 
    Consider an optimal solution $\tau^*$ for $\SuperFam$, and let $\tau_D$ and $\tau_R$ denote the solutions obtained after the disconnect and reconnect steps, respectively. The number of groups assigned nonzero translations in a solution $\tau$ is denoted by $|\tau|$. We use $\tau[H]$ to denote a solution restricted to the groups in $H$. Note that we use a hierarchy $H$ as the subset of $\SuperFam$ that is a hierarchy after the disconnect step; it remains a set of groups and is thus identifiable also in the reconnect step.

    Consider a hierarchy $H$ obtained in the disconnect step, with root $G$. If $G$ is a root of $\SuperFam$, then $\tau^*[H]$ is a feasible solution for $H$, and hence $|\tau_D[H]| \leq |\tau^*[H]|$. Otherwise, since every non-root group in $H$ has exactly one parent in $\SuperFam$, all groups in $H$ lose precisely the ancestral translation of $G$ in $\tau^*$. We can compensate for this by adding the ancestral translation to the translation assigned to $G$. That is, with (at most) one extra translation for $G$, we can modify $\tau^*[H]$ into a valid solution for $H$. Thus, $|\tau_D[H]| \leq |\tau^*[H]|+1$.

    Since the reconnect step modifies only the transformations of multi-parent groups, we have for each hierarchy $H$ that $|\tau_R[H] |\leq |\tau_D[H]|+1$, if the root of $H$ is a multi-parent group, and $|\tau_R[H]| = |\tau_D[H]|$ otherwise. This yields an additive $2m$-approximation. 
    
    We now argue that each multi-parent group in fact incurs at most one additional translation across both steps.
    Given a hierarchy $H$ rooted at multi-parent group $G$, we consider three cases:
    
    \begin{enumerate}
    \item If $H$ contains no original leaves, then $|\tau_R[H]| = 0$, and only the reconnect step may incur an additional translation. 
    \item If $\vec{0} \in P(G)$, that is, if $\vec{0}$ is a preferred vector of $G$ in hierarchy $H$, our algorithm assigns no translation to $G$, as the ancestral translation of a root is always $\vec{0}$. If the feasible solution derived from $\tau^*$ also assigns no translation to $G$, then $|\tau_R[H]| \leq |\tau^*[H]|$. Otherwise, by the correctness proof of \autoref{thm:matchedgiventreecount}, 
    our solution is strictly cheaper than this derived solution, and hence $|\tau_R[H]| < |\tau^*[H]| + 1$. In either case, $|\tau_R[H] |\leq |\tau^*[H]|$, and thus only the reconnect step may incur an additional translation.
    \item If $\vec{0} \notin P(G)$, our algorithm assigns $G$ a nonzero preferred translation by \autoref{thm:matchedgiventreecount}. Modifying this translation in the reconnect step cannot increase the number of nonzero translations. Thus, only the disconnect step may incur an additional translation.
    \end{enumerate}

    Consequently, each multi-parent group incurs at most one additional translation, yielding $|\tau_R| \leq |\tau^*|+m$.
\end{proof}

\section{Proofs for \autoref{sec:complexity}: Complexity and approximability results}

\givenishard*
\begin{proof}
    The theorem follows directly from \autoref{lem:matched_MCGT-NPhard} for matched MCGT, \autoref{lem:unmatched_MCGT_NPhard} for unmatched MCGT, and \autoref{lem:unmatched_MLGT_NPhard} for unmatched MLGT.
\end{proof}

\begin{figure}[h]
    \centering
    \includegraphics{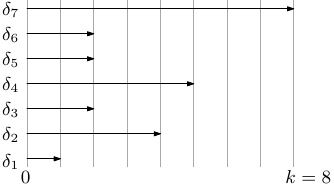}
    \caption{Example construction for $N = \{1, 4, 2, 5, 2, 2\}$, requiring a set $N'$ such that $k =  \sum_{x\in N'} x = 8$. Difference vectors $\delta_1, \ldots,\delta_6 \in \Delta$ represent the values in $N$, and $\delta_7 \in \Delta$ represents $k$.}
    \label{fig:MCGT_construction_example}
\end{figure}

\begin{restatable}{lemma}{matchedMCDTNPhard}
\label{lem:matched_MCGT-NPhard}
Matched MCGT is NP-hard in $\Reals^d$ for any $d \geq 1$, even if $\SuperFam$ includes a singleton group for all $i \in [n]$.
\end{restatable}
\begin{proof}
For $d = 1$, we use a reduction from \textsc{Partition}, which is weakly NP-hard \cite{NP-Completeness}: given a set $N = \{x_1,\ldots,x_n\}$ of $n$ positive integers and $k = \frac{1}{2}\sum_{x\in N}x$, is there a subset $N' \subseteq N$ with $\sum_{x\in N'}x = k$?  The result for higher dimensions follows trivially from this reduction.

Given a \textsc{Partition} instance $N$, we construct a Matched Cardinality instance: a set $\Delta$ of vectors and a family $\Fam$ of groups (see Figure \ref{fig:MCGT_construction_example}). For each integer $x_i \in N$ we add a vector $\delta_i = x_i$ to $\Delta$. 
Furthermore, we add the vector $\delta_{n+1} = k$. 
Finally, we construct $\Fam$ as follows: for each $x_i \in N$, we add both the singleton $\{i\}$ and the pair $\{i, n+1\}$.

We argue that a valid solution $(\Fam^*, \tau^*)$ with cardinality $|\Fam^*| \leq n$ exists if and only if~$N$ admits a partition $N^*$, such that $\sum_{x\in N^*} x = \sum_{x\in N\setminus N^*} x$.

Let $N^*$ be a solution to the \textsc{Partition} instance. For each $x_i \in N^*$ we translate pair $G_i = \{ i , n+1 \} \in \Fam$ by $\tau(G_i) = x_i$; for each $x_i \in N\setminus N^*$ we translate singleton $G_i = \{ i \} \in \Fam$ with $\tau(G_i) = x_i$. 
    Each point $a_i$ for $i \in [n]$ is moved by $x_i = \delta_i$, and point $a_{n+1}$ is moved by $\sum_{N^*} x_i = k$: this is a valid solution using $n$ groups.

Let $(\Fam^*, \tau^*)$ be a valid solution to the Matched Cardinality instance with $|\Fam^*| \leq n$. Since each group in $\Fam$ contains at most one index from $[n]$, covering all $n$ indices requires at least $n$ groups. Hence, $|\Fam^*| = n$ and each $i\in [n]$ must be covered by either its singleton $\{i\}$ or its pair $\{i, n+1\}$. Let $I$ be the set of indices in $[n]$ of points that moved using its pair. Since $\delta_{n+1} = k$, it follows that $\sum_{\delta_i \in I} \delta_i = k$. Thus, the set $N' = \{x_i \mid i \in I$ \} sums to $k$ and is a solution to the \textsc{Partition} instance.
\end{proof}

\begin{figure}[h]
    \centering
    \includegraphics{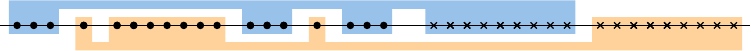}
    \caption{Example construction for
    Theorem~\ref{lem:unmatched_MCGT_NPhard} using the set $N=\{3,1,7,3,1,3\}$. The points of~$A$ (dots) are grouped by these values. We place points of $B$ (crosses) into groups of size $t=9$. A matching minimizing Cardinality is indicated by the colored regions, and
    corresponds to a 3-partition}
    \label{fig:3partition}
\end{figure}

\begin{restatable}{lemma}{unmatchedMCGTNPhard}
\label{lem:unmatched_MCGT_NPhard}
Unmatched MCGT is NP-hard in $\Reals^d$ for any $d \geq 1$, even if $\SuperFam$ includes a singleton group for all $i \in [n]$.
\end{restatable}
\begin{proof}
    For $d=1$, we use a reduction from \textsc{3-Partition}, which is strongly NP-hard \cite{NP-Completeness}: given a set $N = \{x_1, \ldots, x_{3n}\}$ of $3n$ positive integers and $t = \frac{1}{n}\sum_{i=1}^{3n}x_i$, can $N$ be partitioned into triples such that each triple sums to $t$? We assume that $t/4 < x_i < t/2$ for all $i$, such that a subset can achieve a sum of $t$ only if it is indeed a triple \cite{NP-Completeness}. Furthermore, we assume all $x_i > 1$, which can easily be achieved by adding $1$ to all values if there are $x_i = 1$ (and increasing $t$ by $3$) as this preserves the validity of any triple. The result for higher dimensions follows trivially from this reduction.

    We construct an Unmatched Cardinality instance as follows; see \autoref{fig:3partition}. Each $i \in [3n]$, we define a set $A_i$ of $x_i$ points, with unit distance spacing; each $A_i$ is placed at distance 2 from $A_{i-1}$. We use $A = \bigcup_i A_i$ and the family $\Fam$ of permitted groups consists of all $A_i$, as well as all singletons.
    For each $i \in [n]$, we define a set $B_i$ of $t$ points, with unit distance spacing; each $B_i$ is placed at distance 2 from $B_{i-1}$. We use $B = \bigcup_i B_i$, and ensure they are placed disjoint from all points in $A$.

    We argue that a valid solution to the Unmatched Cardinality instance with cardinality at most $3n$ exists if and only if the \textsc{3-Partition} instance has a solution.

    Assume there is a solution to the \textsc{3-Partition} instance. Consider each triple $\{x_i, x_j, x_k\}$ in this solution, and match it to a unique set $B_x$. We move the sets $A_i$, $A_j$, $A_k$ via a translation each to match exactly to the points in $B_x$ -- constructing matching $\phi$ accordingly.
    Each of the $n$ triples is matched to one of the $n$ sets $B_x$. As such, we constructed a solution that uses exactly $3n$ group translations. 

    Assume there is a solution to the Unmatched Cardinality instance of cardinality at most $3n$.
    As each point in $A$ must move, we must use at least $3n$ groups and we can only use this few groups if we select precisely all $A_i$ groups, and no singletons. As there is a distance of two between two $B_x$ groups, each group $A_i$ must be moved to lie wholly within one of the $B_x$ groups. 
    Since the matching $\phi$ must match each point from $A$ to a unique point in $B$, we know that each $B_x$ set must be covered by exactly three $A_i$ sets. This readily defines a \textsc{3-Partition} solution.   
\end{proof}

\begin{restatable}{lemma}{unmatchedMLGTNPhard}
\label{lem:unmatched_MLGT_NPhard}
Unmatched MLGT is NP-hard in $\Reals^d$ for any $d \geq 1$, even if $\SuperFam$ includes a singleton group for all $i \in [n]$.
\end{restatable}
\begin{proof} 
We use a similar construction as in the proof of Theorem~\ref{lem:unmatched_MCGT_NPhard}, but place the target blocks $B$ farther apart such that translating additional singleton groups between target blocks is always more costly in terms of length than using no singleton groups. We additionally replace every item size $x_i$ by $2x_i$ and replace $t$ by $2t$. This preserves the solvability of the \textsc{3-Partition} instance. For simplicity, we continue to denote the scaled values by $x_i$ and $t$. Hence, we may assume without loss of generality that all values $x_i$ and $t$ are even.

Specifically, let $L_A = 3n-2 + \sum_j x_j$ be the total distance between the leftmost and rightmost point of $A$; similarly, let $L_B = t-1$ denote the distance between the leftmost and rightmost points of one set $B_i$.  Let $D = 3n(L_A + \frac{(n+1)L_B}{2})+1$. We then place $B_1$ at distance $D$ from $A$, and place each $B_i$ at distance $D$ from $B_i-1$. As such, a translation from $A$ to $B_i$ has a length at least $iD$, and length at most $iD + L_A + iL_B$.

We now argue that a valid solution to Unmatched Length with total length less than $(\frac{3n(n+1)}{2}+1)D$ exists if and only if the \textsc{3-Partition} instance has a solution. 

For a \textsc{3-Partition} solution, we use the same matching argument as before. We have three groups from $A$ that move to each $B_i$, each with length between $iD + (i-1) L_B$ and $iD + i L_B + L_A$; this ``slack'' of $L_A + L_B$ occurs based on where in $A$ exactly the group moves from, and to where in $B$ exactly. The total length of all movements is thus at most

$\sum_{i = 1}^n 3(iD + L_A + iL_B) = 3D \sum_{i = 1}^n i + 3nL_A + 3L_B\sum_{i = 1}^n i = \frac{3n(n+1)}{2}D + 3nL_A + \frac{3n(n+1)}{2} L_B = \frac{3n(n+1)}{2}D + (D-1) = (\frac{3n(n+1)}{2}+1)D-1$, which is indeed less than $(\frac{3n(n+1)}{2}+1)D$.

In the other direction, an Unmatched Length solution of length less than $(\frac{3 n(n+1)}{2} + 1)D$ implies the existence of a \textsc{3-Partition} as follows.
By the restriction that $t/4 < x_i < t/2$ for all $i$ we know that at least three non-singleton groups in $\Fam$ must move to each set $B_i$. If two groups of size $x_a$ and $x_b$ are used to cover $B_i$, then $x_a+x_b < t$. Since $x_a+x_b$ is even, and $t$ is even, it follows that $x_a + x_b \leq t-2$. Therefore, a block covered by two complete item groups has a deficit of at least $2$ points. Similarly, if four complete item groups contribute to a block, then $x_a+x_b+x_c+x_d > 4\frac{t}{4}=t$, resulting in an excess of at least $1$.

Thus, any deviation from exactly three complete item groups per target block creates either a deficit of at least two points in some target block, or an excess of at least one point in some target block. Since the total number of points is preserved, every excess must be compensated by a deficit elsewhere. Consequently, if some block is not covered by exactly three complete item groups, at least two points must cross from one block assignment to another.

Consider such a crossing point. Let $\delta$ denote the amount by which the corresponding non-singleton group translation overshoots the boundary of the source block. Then the group translation already contributes an additional cost of $\delta$. The singleton must still cover the remaining distance to the neighboring block, which is at least $D - L_B - \delta$. Hence, the total additional cost attributable to this crossing point is at least $\delta+(D-L_B-\delta) = D-L_B$. Since the deficit requires at least two crossing singleton points, the total extra cost is at least $2(D-L_B)$ > D; recall that $D=3n(L_A+\frac{n+1}{2}L_B)+1 > 2L_B$. 

On the other hand, the base cost of moving three complete item groups to each $B_i$ is at least  $\sum_{i=1}^n 3iD = \frac{3n(n+1)}{2}D$.
Therefore, any solution that deviates from assigning exactly three non-singleton groups to every target block has a length of at least $\frac{3n(n+1)}{2}D+D = (\frac{3n(n+1)}{2}+1)D$, contradicting the threshold.

Hence every target block $B_i$ is covered by exactly three complete non-singleton groups from $\Fam$. Since $|B_i| = t$, the sizes of those three groups sum to $t$. The corresponding triples form a valid \textsc{3-Partition}.
\end{proof}

\unmatchedMCDTapproxHardness*
\begin{proof}
    For $d=1$, we reduce from \textsc{Set Cover}, which is NP-hard to approximate within a factor $c'\log m$, for some constant $c' > 0$ \cite{dinur2014analytical}. The result for $d > 1$ follows from this reduction. Consider a \textsc{Set Cover} instance with $m$ elements $U = \{e_1,\ldots, e_m\}$ and $q$ sets $\mathcal{S} = \{S_1, \ldots, S_q\}$. Let $k^*$ be the optimum of this instance, and assume that every element belongs to some set.

    \mypar{Gadgets.} For every element $e_j \in U$, we construct an element gadget consisting of a source point, a sink point and one branch for every set $S_i$ containing $e_j$. Each branch is a sequence of points representing the option of covering $e_j$ using $S_i$.

    For each $S_i$, we define a corresponding difference vector $\delta_i$. We choose these vectors sufficiently far apart such that the intervals $[\delta_i, \delta_i+m+1]$ are pairwise disjoint. In particular, we set $\delta_i = i(m+2)$. 

    We choose a different source-to-sink distance for every element, such that directly matching a source point to its sink induces a difference vector unique to that element. In particular, for the gadget corresponding to $e_j$, let $K_j = j+1$. Suppose for now that its source point $a \in A$ is placed at some $X_j$. We then place its sink point $b \in B$ at $X_j + K_j$, and for every set $S_i$ containing $e_j$, we create a branch consisting of $K_j + 1$ points: $X_j + \delta_i, X_j+\delta_i +1, \ldots, X_j + \delta_i + K_j$. All branch points occur in both $A$ and $B$, whereas the source occurs only in $A$ and the sink only in $B$.

    A branch corresponding to $S_i$ can be used to match the source and sink as follows. We match the source point to the first point of the branch using difference vector $\delta_i$. Consecutive points along the branch are matched using difference vector $1$, and the last point of the branch is matched to the sink using a difference vector of $-\delta_i$. All points in $A$ of unused branches can be matched to their identical copies in $B$ using a difference vector of $0$. Since the zero vector does not contribute to the number of groups, choosing the branch corresponding to $S_i$ uses only two set-specific difference vectors $\delta_i$ and $-\delta_i$, in addition to the common nonzero vector $1$.

    \mypar{Construction.} It remains to determine the positions $X_j$ of the element gadgets. We place them sufficiently far apart such that a matching between two different gadgets cannot accidentally reuse a difference vector arising from another pair of gadgets.

    For this, let $T = \{t_1, \ldots, t_m\}$ be a Sidon set of polynomial magnitude \cite{erdos1941problem}. Its nonzero differences uniquely identify ordered pairs: if $t_h -t_j = t_{h'} - t_{j'}$, then $(h, j) = (h', j')$.

    Let $R = (q+1)(m+2)$. All points of an element gadget lie within an interval of length less than $R$ from its source. We choose a scale $L > 2R$ and place the source of the gadget for $e_j$ at $X_j = Lt_j$. Therefore, the distance between gadgets is large compared to their internal span. 

    We will use the Sidon property to show that a difference vector induced by a matching between two distinct gadgets uniquely identifies the pair of gadgets involved. Suppose the source $X_j$ is matched to a point in the gadget corresponding to $e_h$, where $h \neq j$. Every point in this gadget has position $X_h + y$, for some $0 < y < R$. Hence, the induced difference vector is $L(t_h-t_j) + y$. Suppose that the same difference vector is induced by another source $X_{j'}$ matched to a point in the gadget corresponding to $e_{h'}$. Then $L(t_h-t_j)+y = L(t_{h'}-t_{j'})+y'$, and therefore $L((t_h-t_j) - (t_{h'}-t_{j'})) = y'-y$. Since $|y'-y| < R < L$, the right-hand side has magnitude less than $L$, whereas the left-hand side is a multiple of $L$. Therefore, both sides must be zero, meaning $t_h - t_j = t_{h'}-t_{j'}$ and $y = y'$. By the Sidon property, we have that $(h, j) = (h', j')$. Thus, every difference vector induced by matching a source to a different gadget can be used by at most one source.

    Furthermore, every such difference vector has magnitude greater than $R$, since if $h \neq j$, we have $|L(t_h-t_j)+ y| \geq L-R > R$. In contrast, every difference vector obtained by matching a source within its own gadget has magnitude less than $R$. Hence, the two types of difference vectors cannot coincide.

    \mypar{Correctness.} 
    We first show that a \textsc{Set Cover} gives a solution to the constructed MCDT instance. Let $\mathcal{C} \subseteq \mathcal{S}$ be a \textsc{Set Cover}. For every element $e_j$, choose some set $S_i \in \mathcal{C}$ containing it and use the corresponding branch in its gadget. As described above, this uses the vectors $\delta_i$ and $-\delta_i$, together with the common nonzero vector $1$. All remaining points are matched identically using the zero vector, which does not contribute to the objective. Therefore, if $|\mathcal{C}| = k$, the resulting matching uses at most $2k+1$ nonzero difference vectors. In particular $\text{OPT}_{\text{MCDT}} \leq 2k^* + 1$.

    For the reverse direction, consider any perfect matching $\phi$, and let $\Delta'$ be the set of nonzero difference vectors induced by $\phi$. We construct a set cover of size at most $|\Delta'|$. For every element $e_j$, consider the matching edge leaving its source $X_j$. There are three cases.

    \textbf{Case 1.} 
    The source is matched to a branch of its own gadget. Suppose it is matched to a point of the branch corresponding to $S_i$. The induced difference vector has the form $\delta_i + r$ for $0 \leq r \leq K_j$ and therefore falls within the range $[\delta_i, \delta_i+m+1]$. These intervals are pairwise disjoint, so the difference vector uniquely identifies $S_i$. We add $S_i$ to the cover. If several sources use the same difference vector, they therefore all identify the same set and can be covered by adding $S_i$ only once.

    \textbf{Case 2.} 
    The source is matched directly to its own sink. The induced difference vector is $K_j = j+1$. These vectors are distinct for different elements. Moreover, they have value at most $m+1$, whereas every vector from Case 1 is at least $\delta_1 = m+2$, so they cannot coincide with a vector from Case 1. We choose an arbitrary set containing $e_j$ and add it to the cover.

    \textbf{Case 3.}
    The source is matched to a point in a different gadget. Again, we choose an arbitrary set containing $e_j$. By the argument above, its difference vector can be used by at most one source, and its magnitude is greater than $R$. Hence, it cannot coincide with a vector from Case 1 or 2.

    We can now charge every distinct set selected in Case 1
 to a difference vector that identifies that set. Each element handled in Case 2 and 3 can similarly be charged to its own distinct difference vector. By the arguments above, these vectors are distinct across all three cases. Hence, the resulting cover contains at most $|\Delta'|$ sets. Therefore $k^* \leq |\Delta'|$. Applying this to the optimal MCDT solution gives $k^* \leq \text{OPT}_\text{MCDT} \leq 2k^* + 1$. 

 It remains to relate the sizes of the two instances. Let $d_j$ denote the number of sets containing $e_j$. The constructed point sets have size $n = m+\sum^m_{j=1} d_j(K_j+1)$. Since $d_1 + \ldots + d_m \leq mq$ and $K_j + 1 \leq m+2$, we have $n \leq m+mq(m+2) = O(m^2q)$. The \textsc{Set Cover} hardness holds when $q \leq \text{poly}(m)$, and hence $n = \text{poly}(m)$. On the other hand, $n \geq m$, since there is one source point for each element. Consequently, $\log n = \Theta(\log m)$.

 Finally, suppose unmatched MCDT admits a polynomial-time $\rho$-approximation. On the constructed instance, it returns a solution with a set $\Delta$ of difference vectors satisfying $|\Delta| \leq \rho \text{OPT}_\text{MCDT} \leq \rho(2k^* +1)$. 
 The extracted \textsc{Set Cover} solution $\mathcal{C}$ satisfies $|\mathcal{C}| \leq |\Delta'|$, and hence $\frac{|\mathcal{C}|}{k^*} \leq \rho(2+\frac{1}{k^*}) \leq 3 \rho$, because $k \geq 1$. Thus, a $\rho$-approximation for unmatched MCDT gives a $3\rho$-approximation for Set Cover.

 Since $\log n = \Theta(\log m)$, a $c \log n$-approximation for unmatched MCDT, for sufficiently small constant $c > 0$, would give a $c'\log m$-approximation for \textsc{Set Cover}, contradicting its NP-hardness of approximation. 
\end{proof}

\unmatchedMCDTwtwoHard*
\begin{proof}
    For $d = 1$, we use the same reduction from \textsc{Set Cover} as in the previous theorem (\autoref{thm:unmatched_MCDT_approx_hardness}). It has recently been shown that approximating parameterized $k-$\textsc{Set Cover} is $W[2]$-hard \cite{lin2023constant}. The result for $d> 1$ follows from this reduction.

    Let $k$ be the parameter of the \textsc{Set Cover} instance. From the previous proof, if the instance admits a \textsc{Set Cover} of size at most $k$, then the constructed MCDT admits a solution using at most $2k+1$ groups. Conversely, any MCDT solution using $s$ groups can be transformed in polynomial time into a set cover of size at most $s$.

    Suppose, for contradiction, that unmatched MCDT admits an FPT $\alpha$-approximation for some constant $\alpha \geq 1$. We apply this algorithm to the constructed instance with parameter $2k+1$. Whenever the \textsc{Set Cover} instance admits a solution of size at most $k$, the resulting MCDT solution uses at most $\alpha(2k+1)\leq 3\alpha k$ groups, where $k \geq 1$. By the reverse direction of the reduction, this yields a set cover of size at most $3\alpha k$. 
    
    Hence, an FPT $\alpha$-approximation for unmatched MCDT would give an FPT $3\alpha$-approximation for $k$-\textsc{Set Cover}. Since approximating parameterized $k$-\textsc{Set Cover} within any constant factor is $W[2]$-hard, the same holds for unmatched MCDT.
\end{proof}

\unmatchedMCDTgreedy*
\begin{proof}
    Fix an even integer $k \geq 4$, and let $r = {k \choose 2}$, and $\ell = \frac{k}{2}-1$. The construction has $\ell$ layers. Each layer contains one gadget for every pair $1 \leq i < j \leq k$ of good translations $c_1, \ldots, c_k$. The idea is that each gadget can be matched using two good translations $c_i$ and $c_j$, while it also contains one bad translation $g_h$ shared by all gadgets in layer $h$. Greedy will therefore choose $g_h$, but this choice destroys the good matching inside every gadget of that layer and leaves a different unique translation in each gadget.

    Formally, for layer $h \in [\ell]$ and pair $i < j$, we create a gadget consisting of two source and target points: $A_{hij} = \{0, c_i - g_h\}$ and $B_{hij} = \{c_i, c_i-g_h+c_j\}$. The four possible edges within this gadget have translations $c_i, c_j, g_h$ and $q_{hij} = c_i+c_j -g_h$.

    Choose $c_i = Q^i$ and $g_h = Q^{k+h}$ for a sufficiently large $Q$. Because $c_i$ and $g_h$ are distinct powers of $Q$, all translations $q_{hij}$ are distinct and different from every $c_i$ and $g_h$. We now separate the gadgets so that unintended translations do not occur with high multiplicity. Enumerate the gadgets by $s$, and translate gadget $s$ by $L2^s$, where $L$ is larger than twice the largest distance between any two points within a gadget. A translation between two different gadgets is then dominated by the difference of their offsets: $L(2^t - 2^s)$. Since nonzero differences of powers of two uniquely determine the ordered pair $(s, t)$, the same cross-gadget translation can only occur between the same two gadgets. Such a translation can have multiplicity of at most four. After the greedy phase, one unmatched $A$-point and one unmatched $B$-point remain in each gadget; hence all remaining cross-gadget translations are distinct.

    Taking the two good edges in every gadget gives a perfect matching using only $c_1, \ldots, c_k$. Therefore, $\text{OPT} \leq k$. 
    
    For greedy, each bad translation $g_h$ occurs once in every gadget of layer $h$, so $\mu(g_h) = r$, where $\mu(\delta)$ denotes the multiplicity of translation $\delta$. A good translation $c_i$ occurs $k-1$ times per layer, and therefore $\mu(c_i) = \ell(k-1) < r$. All other translations have multiplicity at most four, so greedy must select a bad translation. Selecting $g_h$ only affects layer $h$, so every unselected bad translation retains multiplicity $r$, while the multiplicities of the good translations only decrease. Thus, greedy selects all $\ell$ bad translations first.

    Afterwards, each gadget has one unmatched point on either side, joined by its distinct translation $q_{hij}$. Hence, greedy needs one additional translation for each of the $\ell r$ gadgets, giving $\text{GREEDY} = \ell+\ell r = \ell (r+1)$. Therefore, $\frac{\text{GREEDY}}{\text{OPT}} \geq \frac{\ell(r+1)}{k} = (\frac{1}{2}-\frac{1}{k})(r+1)$.
    Since $r = {k \choose 2}$, we have $r = \Theta(k^2)$, or equivalently $k = \Theta(\sqrt{r})$, and therefore $\frac{\text{GREEDY}}{\text{OPT}} \geq \frac{r}{2} - O(\sqrt{r})$.
\end{proof}

\unmatchedMCFTNPhard*
\begin{proof}
We reduce from monotone matched MCFT, which is NP-hard \cite{PointSetMappings}. Consider an instance $\Delta = \{\delta_1, \ldots, \delta_n\}$ of monotone matched MCFT, where $\delta_i = (\delta_i^1, \ldots,\delta_i^d) \in \Reals^d_{\geq 0}$. 
     
We construct point sets $A$ and $B$ that realize these difference vectors while forcing their matching. Let $e_1 = (1, 0, \ldots, 0) \in \Reals^d$ and choose $M =1+ \max_{i\in [n]} \delta_i^1$. For each $i \in [n]$, place $a'_i = iMe_1$ and $b'_i = a'_i + \delta_i$.
Under the intended matching $\phi(a'_i) = b'_i $, we have $b'_i - a'_i = \delta_i$. Hence every feasible solution of the matched instance gives a feasible solution of the constructed unmatched instance with the same cost.

It remains to show that the intended matching is the only feasible monotone matching. Suppose that $a'_i$ is matched to $b'_j$ for some $j < i$. Then $b'_j - a'_i = (j-i)Me_1 + \delta_j$. The first coordinate of this displacement is $(j - i)M + \delta_j^1 \leq -M + \delta_j^1 < 0$. Hence, the displacement is not componentwise non-negative and therefore cannot occur in a monotone solution. It follows that $a'_n$ must be matched to $b'_n$. After removing this pair, $a'_{n-1}$ must be matched to $b'_{n-1}$, and continuing inductively shows that $\phi(a'_i) = b'_i$ for every $i \in [n]$.

Therefore, the constructed unmatched instance admits only the intended matching. Under this matching, its difference vectors are exactly the same as those of the original matched instance, so the feasible solutions and their costs are the same. Hence, the two instances have the same optimal cost.
\end{proof}

\unmatchedMLHTNPhard*
\begin{proof}
    We reduce from matched MLHT, which is NP-hard for $d \geq 2$ \cite{PointSetMappings}. Consider an instance $\Delta = \{\delta_1,\ldots, \delta_n\}$ of matched matched MLHT. Let $\|\Delta\|:=\sum_{\delta\in \Delta}\|\delta\|$ be the sum of Euclidean norms of all vectors in $\Delta$. Let $e_1 = (1, 0, \ldots, 0)$ and define $M:=2\|Delta\|+1$.

    We construct points sets $A$ and $B$ as follows. For each $i\in [n]$, place source point $a_i = iMe_1$ and target point $b_i = a_i + \delta_i$. 

    Suppose there is a matched MLHT of length at most $L$. Since the intended matching $\phi(a_i) = b_i$ realizes the same difference vectors as the original matched instance, the unmatched MLHT also has a solution of length at most $L$, by using the intended matching.

    Now suppose the unmatched MLHT has a solution of length at most $L$. Assume for contradiction that an optimal unmatched MLHT solution uses an unintended matching; that is, some $a_i$ is matched to some $b_j$ with $i \neq j$. The length of this vector $\|b_j - a_i\| \geq M - \|\Delta\| > \|\Delta\|$. This contradicts a clear upper bound on the optimal solution of  $L \leq \|\Delta\|$.
    
    Therefore, every optimal unmatched solution must use the intended matching $\phi(a_i) = b_i$.
    For this intended matching, the realized difference vectors are exactly $\Delta$. Thus, the unmatched instance has an MLHT of at most $L$ if and only if the original instance has an MLHT of length at most $L$.
\end{proof}

\unmatchedMLDTNPhard*
\begin{proof}
For $d = 1$, we reduce from $3$-\textsc{SAT}, restricted to instances in which every clause contains three distinct variables. The result for higher $d$ follows from this reduction. Consider an instance of $3$-\textsc{SAT} with $n$ variables and $m$ clauses. 

\mypar{Gadgets.}
For each variable $x_i$ we construct a variable gadget consisting of one point $a_i \in A$ and two points in $B$, placed at offset $\delta_i = Q + i$ and $-\delta_i$, where $Q = 2m(n-1)+1$. We associate $+\delta_i$ with setting $x_i$ to true and $-\delta_i$ with setting $x_i$ to false (see \autoref{fig:unmatched_MLDT_gadgets}).

For each clause $c_\ell$, for $\ell\in [m]$, we construct a clause gadget consisting of one source point $a_\ell \in A$ and three points in $B$, one for each literal. If the clause contains the literal $x_i$, the corresponding point is placed at $a_\ell + \delta_i$, and if it contains $\neg x_i$, the corresponding point is placed at $a_\ell -\delta_i$ (see \autoref{fig:unmatched_MLDT_gadgets}).

\begin{figure}[h]
\centering
    \includegraphics[page=4]{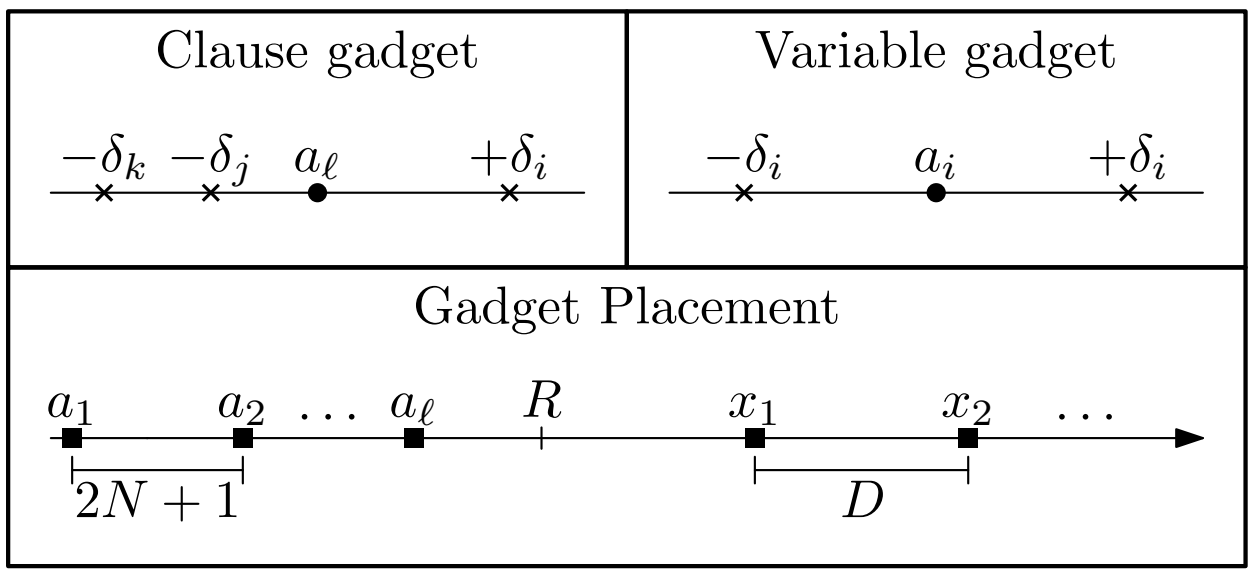}
    \caption{Top left: clause gadgets for clause $c_\ell = (x_i \vee \neg x_j \vee \neg x_k)$. Top right: variable gadgets for variable $x_i$. Bottom: schematic placement of clause (left of $R$) and variable (right of $R$) gadgets.}
    \label{fig:unmatched_MLDT_gadgets}
\end{figure}

To ensure $|A| = |B|$, we add one auxiliary point to $A$ for every variable gadget, and two auxiliary points to $A$ for each clause gadget. All $t = 2m+n$ auxiliary points are placed close to the source point of the corresponding gadget. Specifically, let $p_1, \ldots, p_t$ denote these auxiliary points. If $p_r$ belongs to the gadget with source point $a$, we place it at $a + d_r$, with $d_r= 2^{-(r+1)}$. As such, the total displacement for the auxiliary points $\sum^t_{r=1}d_r < \sum^\infty_{r=1}2^{-(r+1)} = \frac{1}{2}$. Since non-auxiliary points have integer coordinates, and the values $d_r$ are pairwise distinct and lie within the interval $(0, \frac{1}{2})$, the vectors induced by distinct auxiliary points are pairwise distinct and cannot coincide with any vector induced by a non-auxiliary point.

\mypar{Construction.}
We first place the clause gadgets. The source point of clause $c_\ell$ is placed at position $\ell(2N+1)$, with $N=Q+n$. Every point of $B$ in this gadget lies within a distance of at most $N$ from its source point, meaning consecutive clause gadgets are separated by at least one unit.

Now let $R = (m+1)(2N+1)$ be a point strictly to the right of all clause gadgets. Define $D = 2S +2mN+N+1$, with $S = \sum^n_{i=1}(Q+i) = nQ+\frac{n(n+1)}{2}$, and let $K = 2S+2mN + \frac{1}{2}$ be the target cost of our solution. We then place the variable gadget for each $x_i$ so that its source point is placed at $R+iD$. As such, we have $D-N = 2S+2mN+1 > K$. See \autoref{fig:unmatched_MLDT_gadgets} for a schematic illustration of the gadget placement.

\mypar{Correctness.}
Suppose first that the 3-\textsc{SAT} instance is satisfiable. For every variable $x_i$, match its source point using $+\delta_i$ if $x_i$ is true and using $-\delta_i$ otherwise. Since the magnitudes of $\delta_i$ are pairwise distinct, these vectors contribute $S$ to the total cost. 
For every clause, choose a satisfied literal and match the clause source using the corresponding vector. This vector is already induced by the associated variable and therefore introduces no additional cost.
The remaining $n+2m$ auxiliary points can be translated using total distance at most $S$ for the variable gadgets, and $2mN$ for the clause gadgets, plus an additional $\sum_r d_r$ due to their offset. So the auxiliary points contribute strictly less than $S+2mN+\frac{1}{2}$. Thus, the total cost is strictly less than $S+(S+2mN+\frac{1}{2}) = K$.

Conversely, suppose that there exists a matching $\phi$ with cost $L < K$. Consider first the auxiliary points. Each auxiliary point associated with variable $x_i$ is at distance at least $Q+i - d_r$ from every point in $B$, and every auxiliary point belonging to a clause gadget is at distance at least $Q+1 - d_r$ from every point in $B$. Since all auxiliary points induce pairwise distinct vectors, and none can coincide with a vector induced by a non-auxiliary point, their total contribution is strictly greater than $S + 2m(Q+1) - \frac{1}{2}$.

We next consider a variable source $a_i$. A match within its own gadget induces either $+\delta_i$ or $-\delta_i$. Any match to another variable or clause gadget has length at least $D-N> K$. Thus, no solution of cost less than $K$ can contain such a match, which means every variable source is matched within its own gadget and induces exactly one of $+\delta_i$ or $-\delta_i$. As these $n$ vectors are pairwise distinct, they contribute exactly $S$.

The remaining budget for any new vector induced by a clause source is strictly less than $K - (S+2m(Q+1)-\frac{1}{2}) - S = 2m(N-Q-1)+1 = 2m(n-1)+1$. Every vector induced by a clause source has length at least $Q+1$, which exceeds the remaining budget $2m(n-1)+1 = Q$. Therefore, no clause source can introduce a new vector. Hence, every clause source must use one of the vectors already induced by the variable sources. This is only possible, if the clause source is matched to a point within its own gadget, as every selected variable vector has a length of at most $N$, and any match to a point in a different clause or variable gadget has length at least $N+1$. As such, we have that every clause contains a literal whose corresponding vector is induced by its variable source.

We define $x_i$ to be true if the variable source induces $+\delta_i$, and false if it induces $-\delta_i$. Since every clause uses a vector corresponding to its own literals, every clause contains a satisfied literal. Therefore, the original 3-\textsc{SAT} instance is satisfiable if and only if the constructed unmatched MLDT instance admits a solution of cost less than $K$.
\end{proof}

\section{Proofs for \autoref{sec:metrics}: Metric properties}
\metrics*
\begin{proof}
The theorem follows directly from \autoref{lem:MCGT_andMLGT_metric} for MCGT and MLGT, \autoref{lem:MCFT_and_MLFT_metric} for MCFT and MLFT, and \autoref{lem:MLHT_oned_metric} for MLHT in $\Reals$.
\end{proof}

\begin{restatable}{lemma}{MCGTandMLGTmetric}
\label{lem:MCGT_andMLGT_metric}
Matched MCGT and MLGT are metrics.
\end{restatable}
\begin{proof}
Let the optimal solution for $d(A, B)$ and $d(B, C)$ be $(\Fam_1, \tau_1)$ and $(\Fam_2, \tau_2)$, respectively, where $\Fam_1, \Fam_2 \subseteq \SuperFam$. Their union $\Fam = \Fam_1 \cup \Fam_2 \subseteq \SuperFam$ gives a feasible solution from $A$ to $C$, where we add the translation vectors of groups occurring in both solutions to obtain the translation function $\tau$. Clearly, $|\Fam| \leq |\Fam_1|+|\Fam_2|$, and by the triangle inequality of the Euclidean norm, $\sum_{G\in\Fam}\|\tau(G)\| \leq \sum_{G\in\Fam_1}\|\tau_1(G)\| + \sum_{G\in\Fam_2}\|\tau_2(G)\|$. Hence $d(A, C) \leq d(A, B) + d(B, C)$ holds for both matched MCGT and MLGT.    
\end{proof}

\begin{restatable}{lemma}{MCFTandMLFTmetric}
\label{lem:MCFT_and_MLFT_metric}
Matched and unmatched MCFT and MLFT are metrics.
\end{restatable}
\begin{proof}
We begin with matched MCFT and MLFT. Let the optimal solutions for $d(A, B)$ and $d(B, C)$ be $(\Fam_1, \tau_1)$ and $(\Fam_2, \tau_2)$, respectively. Their union $\Fam = \Fam_1 \cup \Fam_2$, with translation function $\tau$ obtained by adding the translation vectors of groups occurring in both families, gives a feasible solution from $A$ to $C$. For every point, the resulting total translation is $(b_i- a_i)+(c_i-b_i) = c_i-a_i$.  Clearly, $|\Fam_1 \cup \Fam_2| \leq |\Fam_1| + |\Fam_2|$, and by the triangle inequality of the Euclidean norm $\sum_{G\in\Fam}\|\tau(G)\| \leq \sum_{G\in\Fam_1}\|\tau_1(G)\| + \sum_{G\in\Fam_2}\|\tau_2(G)\|$. Hence $d(A, C) \leq d(A, B) + d(B, C)$ holds for both matched MCFT and MLFT.

For the unmatched variants, let $\phi: A \rightarrow B$ and $\psi: B \rightarrow C$ be optimal matchings with group families $\Fam_1$ and $\Fam_2$, respectively. Use the composed matching $\psi \circ \phi: A \rightarrow C$. For every group $G \in \Fam_2$, replace $G \subseteq B$ by the set of points in $A$ that are matched to $G$, namely $\phi^{-1}(G) = \{a \in A : \phi(a) \in G\}$. Since arbitrary groups are allowed, we can combine the resulting family with $\Fam_1$ as in the matched setting, obtaining a feasible solution satisfying the same bounds on the number of groups and total translation length. Hence, $d(A, C) \leq d(A, B) + d(B, C)$ also holds for unmatched MCFT and MLFT.
\end{proof}

\begin{restatable}{lemma}{MLHToneDmetric}
\label{lem:MLHT_oned_metric}
Matched and Unmatched MLHT are metrics in $\Reals$.
\end{restatable}
\begin{proof}
    By \cite{PointSetMappings} we have an equivalence between MLHT and the Euclidean Steiner tree on $\Delta \cup \{0\}$, meaning that $d(A, B) = \max(\Delta_{AB}\cup \{0\}) - \min (\Delta_{AB}\cup \{0\})$.

    Since $\Delta_{AC}$ is obtained by adding corresponding vectors from $\Delta_{AB}$ and $\Delta_{BC}$, we have
    \begin{equation*}
        \begin{split}
            d(A, C) &= \max(\Delta_{AC}\cup \{0\}) - \min (\Delta_{AC}\cup \{0\}) \\
            &\leq \max(\Delta_{AB}\cup \{0\}) + \max(\Delta_{BC}\cup \{0\}) - \min (\Delta_{AB}\cup \{0\}) - \min (\Delta_{BC}\cup \{0\}) \\
            &= d(A, B)+d(B,C)
        \end{split}
    \end{equation*}
    Hence, matched MLHT is a metric in $\Reals$.

    For the unmatched MLHT in $\Reals$, consider the optimal matchings between $A, B$ and $B, C$. Composing these matchings yields a matching between $A$ and $C$, whose difference vectors are again sums of corresponding difference vectors. By the same inequality, the cost of this matching is at most $d(A, B)+d(B,C)$. Thus, unmatched MLHT is also a metric in~$\Reals$.
\end{proof}

\nonmetrics*
\begin{proof}
    The theorem follows directly from \autoref{lem:MLDT_not_metric} for MLDT, \autoref{lem:MCDT_not_metric} for MCDT and MCHT, and \autoref{lem:MLHT_not_metric} for MLHT.
\end{proof}

\begin{restatable}{lemma}{MLDTnotmetric}
\label{lem:MLDT_not_metric}
For matched and unmatched MLDT, $\alpha_n =\Omega(n)$.
\end{restatable}
\begin{proof}
We begin with matched MLDT, and give a construction in $\Reals^1$.
Let the translations of $A \rightarrow B$ be $n$ distinct, arbitrarily small positive values $\varepsilon_1, \ldots, \varepsilon_n$, with $E = \sum_i \varepsilon_i$, and let every translation of $B \rightarrow C$ be $1$. Then $d(A, B) = E$ and $d(B, C) = 1$. However $A \rightarrow C$ has translations $1+\varepsilon_1, \ldots, 1+\varepsilon_n$, all of which are distinct, so $d(A, C) = \sum_i(1+\varepsilon_i) = n+E$. Therefore $\frac{d(A,C)}{d(A,B)+d(B,C)} = \frac{n+E}{1+E} \rightarrow n$ as $E \rightarrow 0$. Thus, any relaxed triangle inequality for $n$-point sets requires a factor of at least $\Omega(n)$.

For unmatched MLDT, we place the points of $A$ sufficiently far apart, such that any matching other than the prescribed matching requires a difference vector larger than $n+E$ and is therefore suboptimal. Hence, the same lower bound applies to unmatched MLDT.
\end{proof}

\begin{restatable}{lemma}{MCDTnotmetric}
\label{lem:MCDT_not_metric}
For matched and unmatched MCDT and MCHT, $\alpha_n = \Omega(\sqrt{n})$.
\end{restatable}

\begin{proof}
Let $k = \lfloor\sqrt{n}\rfloor$, and let $X= \{x_1, \ldots, x_k\}$ and $Y = \{y_1, \ldots, y_k\}$, where $x_i = i$ and $y_j = (k+1)j$. Then every pair $(i, j)$ gives a distinct sum $x_i+y_j$.

Create one matched point for each pair $(i, j)$ for $i, j\in [k]$, and assign it difference vectors $\delta_{ij}^{AB} = x_i$ and $\delta_{ij}^{BC} = y_j$. Thus $\delta^{AC}_{ij} = \delta_{ij}^{AB} + \delta_{ij}^{BC} = x_i+y_j$. 
If $n> k^2$, add $n-k^2$ points with repeated difference vectors from the construction. For matched MCDT we have $d(A, B) = d(B, C) = k$. Since all $k^2$ sums are distinct, $d(A, C) = k^2 = n$. Therefore, $\frac{d(A,C)}{d(A,B)+d(B,C)} = \frac{k^2}{2k} = \frac{k}{2} = \Omega(\sqrt{n})$.

For unmatched MCDT, we additionally choose the coordinates of the points in $A$ as suitable scaled powers of two, such that all pairwise nonzero differences are distinct, have an absolute value greater than the largest prescribed displacement, and differ from each other by more than this displacement. Consequently, all displacements between non-corresponding points of $A$ and $C$ are distinct and differ from the prescribed displacements. Since the prescribed displacements of the original $k^2$ points are also distinct, no translation can move more than one of these points to a point in $C$. Hence, $d(A, C)\geq k^2$. Moreover, the prescribed matchings imply $d(A, B)\leq k$ and $d(B, C)\leq k$. Thus, the same lower bound of $\Omega(n)$ holds for unmatched MCDT.

By the equivalence of MCHT to MCDT for any fixed matching \cite{PointSetMappings}, this lower bound holds for matched and unmatched MCHT.
\end{proof}

\begin{restatable}{lemma}{MLHTnotmetric}
\label{lem:MLHT_not_metric}
For matched and unmatched MLHT, in every dimension $d \geq 2$, $\alpha_n = \Omega(\sqrt{n})$.
\end{restatable}
\begin{proof}
Consider the following construction. For $k \geq 1$, let
$A$, $B$, and $C$ be matched point sets of size $n = (k + 1)^2$, doubly indexed by
$0\leq i,j \leq k$, with displacements $b_{ij} - a_{ij} = (i/k, 0)$ and $c_{ij}
- b_{ij} = (0, j/k)$. In particular, note that all displacements are along one of two line segments, and each has length at most one.

Then, because matched MLHT equals the length of a minimum Euclidean Steiner tree spanning the difference vectors and the origin, we have $d(A, B) = d(B, C) = 1$. However, the displacements from $A$ to $C$ form a $(k+1) \times (k+1)$ grid with spacing $1 / k$, containing the origin. The minimum spanning tree (MST) of these points has length $(n-1)/k = k+2$. Since the Euclidean Steiner tree has length at least half of the MST, we have $d(A, C) \geq \frac{k+2}{2}$. Hence, $\frac{d(A, C)}{d(A, B) + d(B, C)} \geq \frac{k+2}{4} = \Omega(\sqrt{n})$. 

For unmatched MLHT, we can enforce the prescribed matching between all three pairs of point sets by sufficiently spacing separate equally indexed points from different indexed points, as in the NP-hardness proof for unmatched MLHT (\autoref{thm:unmatched_MLHT-NPhard}). Therefore, the same $\Omega(\sqrt{n})$ bound carries over to unmatched MLHT.
\end{proof}

\end{document}